%% file: main.tex
\pdfoutput=1
\documentclass[11pt]{article}
\usepackage[T1]{fontenc}
\usepackage[utf8]{inputenc}
\usepackage{lmodern}
\usepackage[margin=1in]{geometry}
\usepackage{amsmath,amssymb}
\usepackage{graphicx}
\usepackage{booktabs}
\usepackage{array}
\usepackage[font=small,labelfont=bf]{caption}
\usepackage[round,authoryear]{natbib}
\usepackage{microtype}
\usepackage{xurl}
\usepackage[section]{placeins}
\usepackage[hidelinks]{hyperref}
\graphicspath{{figures/}}
\input{numbers}
\hypersetup{pdftitle={Report-source composition and turbulence-intensity shares in the U.S. pilot-report archive, 2001-2025},
  pdfauthor={Denys Kolomiiets}}

\title{Report-source composition and turbulence-intensity shares in the U.S.\ pilot-report archive, 2001--2025}
\author{Denys Kolomiiets\\Independent researcher, Lisbon, Portugal\\Corresponding author: denys@himaxym.com\\ORCID: 0000-0003-3212-3251}
\date{}

\begin{document}
\maketitle

\begin{abstract}
\input{abstract}
\end{abstract}


\section{Introduction}

Clear-air turbulence (CAT) at cruise altitudes is expected to become more frequent as vertical wind shear in the jet streams increases. Climate-model studies project more moderate and severe CAT over the North Atlantic and elsewhere under higher greenhouse-gas concentrations \citep{williams2013intensification,williams2017increased,storer2017global,williams2022climate,kim2023global}, and the fastest upper-level jet-stream winds are projected to become faster \citep{shaw2024fast}. Reanalyses also show changes that have already happened. \citet{lee2019increased} found that vertical shear in the North Atlantic jet stream at 250\,hPa increased by about 15\% from 1979 to 2017 in three reanalyses. \citet{prosser2023evidence} found, in ERA5 for 1979--2020, the largest increases in moderate-or-greater CAT over the North Atlantic and the continental United States, with relative increases of 37\% and 29\%, and \citet{foudad2024past} reported past and projected CAT trends over the Northern Hemisphere. Turbulence-related accidents made up more than a third of U.S.\ Part~121 air carrier accidents in 2009--2018 \citep{ntsb2021turbulence}, so whether such trends are visible in what aircraft encounter matters to operators as well as to climate science.

Direct observations are less clear. Automated eddy-dissipation-rate (EDR) reports exist for only part of the fleet and for a short period \citep{sharman2014description,ko2023comparison}. \citet{kaluza2026climatology} used eight years of automated reports (2017--2024) for a climatology and made no trend estimate. \citet{tenenbaum2022aircraft} compared aircraft observations and reanalyses over the North Atlantic for 2002--2020 and cautioned that aircraft sample turbulence with a bias, because crews try to avoid it and avoidance procedures change over time. Pilot reports (PIREPs) cover a longer period. They were never meant for quantitative use, and \citet{schwartz1996quantitative} concluded that the frequency and intensity of reported phenomena should not be inferred from their reported distribution alone, because operational constraints shape what is reported. PIREPs have nonetheless been used for turbulence statistics in the United States and South Korea \citep{wolff2008climatology,kim2011statistics}. \citet{wolff2008climatology} built a climatology of U.S.\ upper-level turbulence from PIREPs for 1994--2005. They handled traffic bias by mapping the ratio of moderate-or-greater reports to all reports, and they observed an increasing ratio with time whose significance their 12-year record could not assess.

The Iowa Environmental Mesonet (IEM) archive of U.S.\ PIREPs starts in December 2000 and has made a 25-year record easy to download \citep{iem2026pireps}. Two recent theses drew on it. \citet{rodgers2026clearair} reported that the average reported turbulence intensity over the contiguous United States shows a slight decreasing trend for 2001--2025 and suggested that it could reflect improved avoidance procedures. \citet{rodrigueznazario2025invisible} combined reports from the archive for 2003--2023 with MERRA-2 in a study of jet-stream shifts and CAT. Machine-learning studies use the same reports as labels \citep{gokdeniz2026predictive}. The abstracts of these studies do not describe tests of the archive for inhomogeneities.

Climate science has a long tradition of checking station records for inhomogeneities caused by changes in instruments, sites and observing practice before estimating trends \citep{peterson1998homogeneity,lund2002detection,reeves2007review}. A PIREP is a voluntary verbal or datalink report. Its content depends on who solicits it, who enters it and through which channel, which aircraft fly, and which vocabulary is in use. Many reports in the archive carry a tag that names the channel or the entering facility. The Federal Aviation Administration (FAA) documents one of them: \texttt{AWC-WEB} followed by a code marks a report submitted by an airline dispatcher or a Center Weather Service Unit (CWSU) meteorologist directly to the Aviation Weather Center (AWC), the code naming the airline or the air route traffic control center (ARTCC) of the CWSU \citep{faa2016ac0045h,faa2016ac0030c}. Other tags name an ARTCC and sometimes a position within it. When the mix of such report-source streams changes, or a stream changes how it reports, shares computed over the whole archive change as well.

This paper treats the archive as an inhomogeneous observing system and asks which trend statements it can support. Whether turbulence itself has a climate trend is outside its scope. The contributions are:
\begin{enumerate}
\item a cleaned, hashed 2001--2025 PIREP corpus with a tested decoder of the turbulence group, documented de-duplication rules, a fix for altitude groups that the archive's own field leaves empty, and a comparison with a keyword rule;
\item a classification of reports into report-source streams from the tags in their text, with tests on archive strings and a table of the tags, their frequency over time and their intensity shares;
\item a decomposition of the change in the moderate-or-greater share into a part due to the mix of sources and a part within sources, with sources defined as streams, as tags and as centers, and a breakdown of untagged reports by the center whose airspace holds the report position;
\item a change-point detector whose penalty was calibrated by a simulation study against a constant level with autocorrelated noise, with the plan of the study committed to version control before its code was written, the false-break rate and the bias of within-segment trends that the calibration implies, and a test of steps against smooth change;
\item naive, source-adjusted and within-stream trend estimates with block-bootstrap intervals whose coverage was checked by simulation, and guidance for users of PIREPs in climate work.
\end{enumerate}

\section{Data}
\label{sec:data}

\subsection{Source and download}
% sources: memo_numbers.csv (raw_files, raw_records_*), P3_T20_corpus_numbers.csv
The IEM serves decoded PIREP bulletins through a public web service with source code on GitHub \citep{iem2026pireps}. IEM states that the materials on its website are in the public domain and may be used freely for any lawful purpose, and asks that the Iowa Environmental Mesonet of Iowa State University be credited \citep{iem2026disclaimer}. Each record carries the report time, the aircraft type (the /TP group), the full report text truncated to 254 characters, IEM's extract of the first turbulence (/TB) and icing groups, the flight level and a position decoded from the /OV group. The archive was downloaded one calendar month per request, sequentially, on 30 November 2026: \nRawFiles{} monthly files and \nRawRecords{} records for January 2001 to October 2026. A manifest records the SHA-256 hash of every response. IEM describes the archive as incomplete, backfilled from NCEI for early March 2003 to 20 January 2015 with limited confidence, and reprocessed occasionally (location fixes in April 2021 and February 2025), so the hashes pin the state of the archive on the download date. IEM documents a product identifier (the raw bulletin a record came from) only for reports after 31 July 2024; in the downloaded files \pidShareMid\% of the records of October 2004 to September 2014 also carry one, against none before October 2004 and \pidShareLate\% from October 2014 to July 2024, which the documentation does not explain. The archive holds bulletins of type UA (routine, \nUA{} records) and UUA (urgent, \nUUA{} records); \nNoType{} records carry neither token, and automated EDR reports are not in the archive. The year 2001 has \nZeroDaysTwoKOne{} days without any record. It is included in the full-period analyses, and windows starting in 2003 and 2005 are reported alongside. The incomplete year 2026 is excluded.

Terms are used as follows. A \emph{record} is one row of the IEM files. A \emph{report} is one PIREP after de-duplication (Section~\ref{sec:dedup}). A report is \emph{turbulence-describing} (TD) if its /TB group carries an intensity above NEG.

\subsection{Decoding the turbulence group and the altitude}
% sources: P3_T20_corpus_numbers.csv, T17_naive_vs_parser.csv, P2_T00_tests.csv
The /TB group was decoded by a rule-based parser written for this study. Groups are split at a slash only when it is followed by a known PIREP tag, so \texttt{/TB LGT/MOD CHOP} remains one group (IEM's extract stops at the first slash). Intensity words are mapped by meaning across spelling variants (MDT and MOD, SVR and SEV, SMTH and NEG, glued forms such as \texttt{LGTCHOP}). Two intensities one category apart give a half category (LGT-MOD); a wider range takes its midpoint and is flagged. The resulting scale has seven classes: NEG, LGT, LGT-MOD, MOD, MOD-SEV, SEV and EXTRM. The report intensity is the maximum over all layers and times in the group, so \texttt{CONS LGT OCNL MOD} counts as MOD. \nMultiInt{} of the \nTDall{} TD reports of 2001--2025 name more than one intensity, and for \nMaxNotFirst{} of them the maximum is MOD or above while the first named intensity is not; Section~\ref{sec:res-sens} reports the first-named rule as a sensitivity analysis. MOD+ means MOD or above (moderate or greater), so LGT-MOD is not MOD+. The parser has \nTests{} unit tests on strings copied from the archive. Of the \nTBGroups{} reports of 2001--2025 with a /TB group, \pctTBok\% yield an intensity, \pctTBunspec\% contain turbulence words without an intensity (\texttt{CHOP}, \texttt{LLWS}, \texttt{MTN WAVE}) and \pctTBunparsed\% are unparsed. Known edge cases are rare in the primary sample (Section~\ref{sec:sample}): \nNegRange{} reports with a NEG-to-positive range read at its midpoint, \nIcingTB{} TD reports whose /TB group contains icing words, and \nLtgChop{} reports of \texttt{LTG CHOP} read as light chop.

A keyword rule applied to IEM's turbulence field (MOD+ if the field contains MOD, SEV or EXTRM) misses the MDT and SVR spellings that were common before 2007, counts LGT-MOD as MOD+ and counts SMOOTH as turbulence. At cruise it gives a MOD+ share of \kwShareA\% in 2001 and \kwShareB\% in 2016, against \psShareA\% and \psShareB\% from the parser (Figure~\ref{fig:parser}). The keyword rule alone would produce an apparent increase of \kwRelInc\%.

IEM's flight-level field is empty when the report writes the level with a space (\texttt{/FL 075}), a format concentrated in 2003--2007. The altitude used here is the parser's reading of the /FL group, with IEM's field as fallback; it is missing for \nAltMissOwn{} reports of 2001--2025, against \nAltMissIem{} for IEM's field alone.

\subsection{De-duplication}
\label{sec:dedup}
% sources: memo_numbers.csv (n_body_unique, obs_groups_*), P3_T20_corpus_numbers.csv, P3_T21_exact_duplicate_share_by_month.csv
Two kinds of copies were removed. Exact re-transmissions have the same minute and identical text after the bulletin prefix. They make up \pctDupEarly\% of the records from January 2001 to February 2005 (\pctDupFirst\% in January to April 2001), between \pctDupMidMin\% and \pctDupMidMax\% in March 2005 to May 2007, and at most \pctDupLateMax\% in any later month except January 2015, when IEM's backfill overlaps the live feed and they make up \pctDupJan\% of the records. Re-worded copies of one report share the minute, aircraft type, /FL digits and /OV station; one representative is kept per group, preferring the copy whose /TB group parses and has the highest intensity. Of \nRecordsTwoK{} records with a time in 2001--2025, \nBodyUnique{} remain after the first step and \nReports{} after the second (\pctDupRemoved\% removed). Only \nConflictGroups{} of \nMultiGroups{} multi-copy groups carry conflicting /TB intensities.

\subsection{Analysis sample}
\label{sec:sample}
% sources: P2_T03_sample_flow.csv
The analysis sample contains reports at 25{,}000--45{,}000\,ft over the contiguous United States (24.5--49.5$^\circ$N, 66.5--125$^\circ$W) in 2001--2025, with an intensity in the /TB group, and without wake-turbulence or low-level wind-shear labels. Of \nCruiseConus{} cruise reports over the contiguous United States, \nCruiseConusOK{} have an intensity and \nCruiseConusTD{} are turbulence-describing. Covariates are four altitude bands of 5{,}000\,ft, three longitude regions (West of 105$^\circ$W, Central 105--90$^\circ$W, East of 90$^\circ$W), calendar month and aircraft class.

\subsection{Aircraft classes from a public type-designator source}
\label{sec:aircraft}
% sources: P2_T01_acclass_coverage.csv, P2_T02_acclass_vs_rules.csv, analysis/aircraft_class_acd.csv
Aircraft classes come from the FAA Aircraft Characteristics Database (October 2024 release; \nACDtypes{} ICAO type designators), which gives for each designator the engine class, the maximum take-off weight and the FAA Consolidated Wake Turbulence (CWT) category, A (largest) to I (smallest) \citep{faa2024acd}. It is a U.S.\ federal government work; the FAA page carries no license statement, and such works are not subject to copyright in the United States. The /TP string is matched exactly to a designator, then after removing prefixes, suffixes and spaces, and finally through a documented table of \nAliases{} family strings (for example \texttt{B757} to B752 and B753). A family string receives a class only when all its members share it. Jets are grouped by CWT category into aircraft classes: heavy (A--D), upper-large (E--F; the B757 and the A320 and B737 families), lower-large (G; regional jets and large business jets) and small (H--I). \emph{Transport jets} are the first three classes. Exact matches cover \pctACexact\% of cruise turbulence-describing reports and the alias table a further \pctACalias\%; \pctACunmatched\% remain unmatched, mostly strings such as \texttt{NMRS} (numerous aircraft) and \texttt{UNKN}. Upper-large jets account for \pctACupper\% of cruise turbulence-describing reports. The lookup replaces an earlier rule table and corrects its errors, for instance Gulfstream G500 and G600 jets (\texttt{GA5C}, \texttt{GA6C}) that the rules had classed as piston aircraft. The \emph{primary sample} contains the \nTransportTD{} turbulence-describing reports from transport jets.

\subsection{Report-source streams}
\label{sec:streams}
% sources: P3_T01_stream_by_year.csv, P3_T02_tag_table.csv, P3_T04_untagged_tail_tokens.csv, analysis/pirep_source.py
Each report was assigned to a report-source stream from tags in its text (Table~\ref{tab:streams}). The tags usually close the remarks (/RM). Only the part of the report after the /OV, /TM, /FL and /TP groups is searched, because those groups carry navaid, airport and aircraft identifiers that can look like ARTCC identifiers (the Zuni VOR, for example, is \texttt{ZUN}). The streams, in order of precedence, are:
\begin{description}\sloppy
\item[AWC-A:] \texttt{AWC-WEB} followed by an airline code (\texttt{AWC-WEB:SWA}, \texttt{AWC-WEB:ASA}, \texttt{AWC-WEB:DAL});
\item[AWC-F:] \texttt{AWC-WEB} followed by an ARTCC or other FAA facility code (\texttt{AWC-WEB:KZFW}, \texttt{AWC-WEB:FAAZLA}), or \texttt{AWC-WEB} together with an ARTCC or CWSU tag (\texttt{ZFW AWC-WEB});
\item[AWC-N:] \texttt{AWC-WEB} with no code and no facility tag, the form used from 2016;
\item[ART-FD:] an ARTCC identifier with a suffix FD, FDC or FDCS, glued or separated (\texttt{ZTLFD}, \texttt{ZKC FDC/AF}, \texttt{ZKC/FD1}, \texttt{ZAB/FDCS});
\item[ART-O:] any other ARTCC tag: a plain identifier (\texttt{ZDV}, \texttt{FM ZKC}, \texttt{..ZSE}, \texttt{KZHU}), a CWSU tag (\texttt{(CWSU ZAN)}, \texttt{ZOACWSU}), a WC suffix (\texttt{ZDVWC-04}) or a traffic management unit (\texttt{ZAB TMU});
\item[UNT:] no tag. Flight-service tags (\texttt{AKFSS}) occur almost only in Alaska; the \nFSSprim{} flight-service-tagged reports of the primary sample are counted here.
\end{description}
The remarks are searched as written, so a level or position repeated inside them does not hide a tag that follows. Identifiers typed without a space after the preceding word (\texttt{/RMZLC}, \texttt{CWSUZDV}, \texttt{MTN WAVEZLC}) or with glued position letters (\texttt{ZDVFDXV}, \texttt{ZKCFDCAF}) are recognized as well, but an identifier inside a longer word is not. The FAA documents the meaning of \texttt{AWC-WEB} (Section~1), and the product identifier gives an independent check of it for recent years: of the \pidKkciN{} reports of 2024--2025 from bulletins issued by the AWC (originator KKCI), \pidKkciAwc{} carry an \texttt{AWC-WEB} tag, against \pidOtherAwc{} of the \pidOtherN{} reports from other bulletins. The meaning of the other tags, including the flight-data (FD) suffixes, is not documented in the archive and is read here from their form only. At Kansas City ARTCC, routine PIREPs are processed through the flight data unit \citep[p.~25]{ntsb2017pirep}, which is consistent with, but does not establish, the reading of the \texttt{ZKC FDC} tags. The classifier has \nSrcTests{} unit tests on archive strings. Among untagged primary-sample reports, the most frequent final tokens are intensity words, levels and phase-of-flight remarks (\texttt{CHOP}, \texttt{MOD}, \texttt{LGT}, \texttt{340}, \texttt{DURC}), so no frequent tag form was left unclassified. Table~\ref{tab:tags} lists the most frequent tags with their years and MOD+ shares.

\begin{table}[tbp]
\centering
\caption{Report-source streams in the primary sample (turbulence-describing cruise reports from transport jets over the contiguous United States, 2001--2025). Years: first and last year with at least 100 reports in the stream. Peak share: largest annual share of the primary sample, with its year. MOD+: share of MOD+ among the stream's reports, pooled over its years. Range: range of the annual MOD+ shares in years with at least 500 reports.}
\label{tab:streams}
\scriptsize
\setlength{\tabcolsep}{4pt}
\input{tables/tab_streams}
\end{table}

\section{Methods}
\label{sec:methods}

\subsection{Outcomes}
The primary outcome is the share of MOD+ among turbulence-describing reports, $P(\text{MOD+}\mid\text{TD})$. It does not depend on how often crews report smooth air. The second outcome is MOD+ among all reports with an intensity, including NEG; \citet{wolff2008climatology} call it the MOG/total ratio, and it is called the W\&S ratio below. The NEG share, the SEV+ share and the full seven-class scale are analyzed alongside.

\subsection{Monthly index}
Cells are defined by month (300 months), altitude band, region and aircraft class. A quasi-binomial generalized linear model \citep{wedderburn1974quasi} with a logit link and Pearson-estimated dispersion, $\operatorname{logit} p = \alpha_t + \text{band} + \text{region} + \text{class}$, gives a mix-adjusted monthly log-odds index $x_t=\hat\alpha_t$ with sampling variance $v_t$. Months with fewer than 30 reports are excluded (August and September 2001, which hold \nDroppedReports{} reports). Source-adjusted and tag-adjusted indices add the stream or the tag as a further covariate; an index for a single stream uses only that stream's reports.

\subsection{Change-point detection and its calibration}
\label{sec:cpd}
% sources: P2_T17_detection_settings.csv, P3_S0_calibrated_settings.csv, P3_S1_null_calibration.csv
The index is modeled as $x_t = s_{m(t)} + \mu_{k(t)} + e_t$ with a calendar-month effect $s$, a piecewise-constant level $\mu$ and $\operatorname{Var}(e_t)=v_t+\tau^2$, where $\tau^2$ is month-to-month variance beyond sampling noise. Breaks are found by PELT \citep{killick2012optimal}, implemented in ruptures \citep{truong2020selective}, with the weighted Gaussian cost $\sum_t w_t (y_t-\bar y_w)^2$, $w_t = 1/(v_t+\tau^2)$, on the deseasonalized series $y_t=x_t-s_{m(t)}$. The seasonal effects, the segment levels and $\tau^2$ are re-estimated by weighted least squares after each segmentation until the set of breaks stops changing. A \emph{break} is the first month of a new segment, a \emph{segment} is the period between breaks, and a \emph{step} is the change in level at a break, expressed as an odds ratio. The minimum segment length is 12 months.

The cost treats the residuals as independent, but they are autocorrelated, and change-point tests that ignore autocorrelation find too many changes \citep{lund2007changepoint,beaulieu2018distinguishing}. The penalty per break, $\beta = c\log T$, was therefore calibrated by simulation (Section~\ref{sec:sim}). An earlier, unpublished draft of this paper (Section~\ref{sec:history}) used $c=3$, a simplification of the modified BIC of \citet{zhang2007modified}, whose penalty also contains a term in the segment lengths; that setting is kept as a sensitivity analysis. Detection is repeated with $c=2$, 3, 4, 5, 7, 10 and 12 and with the $c$ calibrated at a higher autocorrelation, minimum lengths of 6 and 24 months, the long-run-variance penalty of the earlier draft, binary segmentation, a piecewise-linear cost (a level and a slope per segment, with its own calibrated penalty), and series starting in 2003 and 2005. The same detector is applied to the other outcomes, to the source- and tag-adjusted indices, to each stream and to every altitude band, region, aircraft class and season.

Uncertainty in the break dates comes from a residual moving-block bootstrap \citep{kunsch1989jackknife}: standardized residuals are resampled in blocks of 12 months, added to the fitted levels, and detection is re-run ($B=\nBootBreaks$). For each break the bootstrap gives the share of replicates with a break within six months and the 5--95\% range of the nearest replicate break. Breaks are also compared with level shifts in \nIndicators{} monthly archive indicators that do not involve the reported intensity (duplicate shares, format, vocabulary, Alaska flight-service share and archive fields), dated during data preparation with PELT on standardized series of all records, at all altitudes and including Alaska ($\beta=3\log T$, minimum 6 months). The shares of urgent reports are kept out of this set, because urgent reports are filed for severe conditions and their share depends on the outcome; the comparison with them included is given as well. The chance baseline is the share of all months that lie within $\pm3$ months of at least one indicator break.

\subsection{Simulation study}
\label{sec:sim}
% sources: P3_S1_null_calibration.csv, P3_S2_scenarios.csv, P3_S4_interval_coverage.csv, P3_S5_slope_bias.csv
The design of the study was written down as a plan and committed to the project's git repository before the simulation code was written (file \texttt{PREREG-DETECTOR-CALIBRATION-2026-11-30.md}, deposited with the code and the commit log of the repository; \citealt{kolomiiets2026deposit}). The commit times come from the author's computer; there is no external timestamp. The plan was written after the results of the earlier draft and the null simulations of an independent AI-assisted review (Claude Fable 5.2; see Use of artificial intelligence) were known. Simulated series keep the observed sampling variances $v_t$ (and thus the observed monthly sample sizes), the observed seasonal effects and $\tau^2=\tauSqFirst$, and add Gaussian AR(1) noise with lag-1 autocorrelation $\rho$ from 0 to 0.7, treating sampling and extra variance alike as autocorrelated. Mean functions are a constant, the linear trend fitted to the index (odds ratio \simTrueOR{} per decade), natural splines with 4 and 8 degrees of freedom fitted to the index, and steps at two candidate break lists. The calibration rule of the plan sets $c$ to the smallest grid value for which a constant series gives at least one break in at most 5\% of \nSimNull{} replicates at $\rho=\rhoCal$. The plan took $\rho$ from four fits of the earlier draft that it listed as flexible (six steps, natural splines with 16 and 24 degrees of freedom, and piecewise-linear segments), whose residual autocorrelations are 0.34 to 0.48, and rounded the largest up. A spline with 8 degrees of freedom, with a residual autocorrelation of \rhoDfEight, was not in that list; Section~\ref{sec:res-sim} shows why the choice matters. The piecewise-linear cost was calibrated in the same way on the linear trend. The study also measured how often the detector cuts smooth change into steps, the bias of a pooled within-segment slope fitted after detection, and the coverage of moving-block bootstrap intervals for a linear slope with blocks of 6 to 36 months.

\subsection{Shape comparison}
\label{sec:shape}
% sources: P3_S3_shape_comparison.csv, P3_S3b_shape_test.csv
Shapes fitted to the primary index (constant, linear, natural splines with 4 to 24 degrees of freedom, steps at the calibrated breaks and at the earlier draft's breaks, piecewise-linear segments and continuous hinges without jumps) are compared by a BIC computed under heteroscedastic Gaussian AR(1) errors, with the autocorrelation and the scale estimated by maximum likelihood and each break location counted as a parameter. Whether steps can be told apart from smooth change is tested by a parametric bootstrap: the BIC difference between the best spline and the calibrated steps is recomputed on \nShapeReps{} series simulated from each fitted hypothesis, with detection and spline choice repeated in every replicate. The decision rule was fixed in the simulation plan: steps are called distinguishable only if the observed difference is unlikely under the smooth hypothesis ($p<0.05$) and likely under the step hypothesis; smooth change is preferred in the reverse case; otherwise the series is said not to distinguish the two.

\subsection{Source composition and within-stream change}
\label{sec:decomp}
% sources: P3_T11_decomposition.csv, P3_T13_source_adjusted_steps.csv
The change in the pooled MOD+ share $P=\sum_s w_s p_s$ between two periods, where $w_s$ is the share of stream $s$ in the TD reports and $p_s$ its MOD+ share, is split into a composition part $\sum_s \Delta w_s\,\bar p_s$ and a within-stream part $\sum_s \bar w_s\,\Delta p_s$, with bars denoting the mean of the two periods \citep{kitagawa1955components}. A stream present in only one period contributes $w_s p_s$ to the composition part. The decomposition is computed on raw shares at three levels of source. The first is the stream. The second is the \emph{tag}, the code that the classifier returns: an airline or facility code after \texttt{AWC-WEB}, or an ARTCC identifier with its position suffix (\texttt{ZKC/FDC}, \texttt{ZDV/WC}); \nTagLevels{} tags with at least 1{,}000 primary-sample reports keep their own level and the rest are pooled per stream. The tags of one ARTCC are its \emph{tag forms}. At the third level, the \emph{center}, they are pooled: \texttt{ZKC}, \texttt{ZKC/FDC}, \texttt{AWC-WEB:KZKC} and \texttt{ZKC AWC-WEB} count as one source, each airline code is a source, and untagged reports are one source. A variant of the center level splits untagged reports by the ARTCC whose airspace holds the report position, a field of the IEM files that IEM fills by a spatial lookup of the decoded position. Whether a new tag form at a center is a new source or a change of practice at the same source is a matter of definition, and the composition part depends on it (Section~\ref{sec:res-decomp}). In a model-based version, the step models of Section~\ref{sec:models} are refitted with stream or tag fixed effects. In trend models with tag or center fixed effects a tag or center keeps its own level only if it has at least 1{,}000 reports in the window; others fall back to their stream, and stream remainders below that size are pooled. This rule was adopted after a first bootstrap run for 2005--2015 with whole-period tag levels had given a degenerate interval (0.00 to infinity), because some tags have a handful of reports inside that window. It leaves \nTagLevAA, \nTagLevDD{} and \nTagLevEE{} tag levels in the windows 2001--2025, 2005--2015 and 2015--2025, while the step models use the \nTagLevels{} whole-period tags.

\subsection{Trend models and intervals}
\label{sec:models}
All models are quasi-binomial GLMs on cells of year-month, altitude band, region and aircraft class, with calendar month, altitude band, region and class as covariates and time $t$ in decades:
\begin{align*}
\text{naive:}\quad & \operatorname{logit} p = \beta t + \text{covariates},\\
\text{source-adjusted:}\quad & \operatorname{logit} p = \beta t + \text{stream (or tag, or center)} + \text{covariates},\\
\text{steps:}\quad & \operatorname{logit} p = \gamma_{k} + \text{covariates},\\
\text{pooled within-segment slope:}\quad & \operatorname{logit} p = \gamma_{k} + \beta t + \text{covariates},
\end{align*}
where $k$ indexes the segments of the calibrated break list. Within-stream trends fit the naive model to one stream's reports over the years in which it has on average at least 30 reports per month. Intervals come from a month-block bootstrap in which blocks of consecutive months are drawn with replacement and all cells of a drawn month enter together. For trends, moving blocks of \blockLen{} months are drawn across the window, the length set by the coverage rule of the simulation plan (Section~\ref{sec:res-sim}). For the step models the blocks are drawn inside each segment, so that every segment keeps its length. They are circular blocks of a quarter of the segment, between 6 and \blockLen{} months long, so that every month of a segment is equally likely to be drawn (Table~\ref{tab:blocks}). The previous draft drew two moving blocks of half the segment. Months near the ends of a segment were then drawn less often than those in the middle, and in an index-level simulation those intervals covered the true step in only \stepCovOld\% of series at $\rho=0.5$ and missed their own point estimate in \stepOutOld\% (Table~\ref{tab:coverage}). The circular scheme was chosen among four candidates by a rule written into the check script before it was run. It covers the true step in \stepCovMin\% to \stepCovMax\% of series (mean \stepCovMean\%) at $\rho=0.5$ and in \stepCovSevenMin\% to \stepCovSevenMax\% at $\rho=0.7$, and it never missed its own estimate. Both coverage checks use index-level fits; that their results carry over to the cell-level GLMs, which resample the same months, is an assumption. Percentile intervals use $B=999$ throughout. Refits start from the full-data estimates; a refit that diverges, as some did when a source level was absent from the resampled months, is repeated from default starting values without the absent levels. The full window holds only about eight blocks of \blockLen{} months, and the interval bounds carry noticeable Monte Carlo error: in the earlier draft two runs for 2001--2025 that differed only in $B$ (999 and 499) and in the random seed gave upper bounds of 0.83 and 0.78 for the same estimate (both tables are in the deposit). Models fitted to the same months draw the same resamples, so the trend without source terms is one run, reported in Tables~\ref{tab:naive} and~\ref{tab:trends}, and the steps without source terms are one run, reported in Tables~\ref{tab:regimes} and~\ref{tab:srcsteps}; the analysis code checks this and checks that every reported point estimate lies inside its interval. Quasi-likelihood intervals are given for comparison. Slopes for single segments are not estimated: over two years, expressed per decade, they are extrapolations.

The ordinal model is a cumulative-logit model \citep{mccullagh1980regression} of the seven classes, fitted with frequency weights in MASS \citep{venables2002modern} with segment steps and the covariates above, once with and once without a pooled slope; a second version uses the six classes above NEG. Its intervals use the same circular within-segment blocks with $B=199$. Steps are also estimated at the thresholds LGT-MOD+, MOD+, MOD-SEV+ and SEV+. A generalized additive model \citep{wood2011fast} with a smooth function of time (60 basis functions, REML) and a cyclic seasonal term shows the smooth alternative to steps.

\subsection{Sensitivity analyses}
Sensitivity analyses cover the intensity rule (first named intensity instead of the maximum; reports naming a single intensity only), the windows 2003--2025 and 2005--2025, the W\&S ratio, the NEG and SEV+ shares, LGT-MOD counted as MOD+, the West and the Central and East regions, duplicates kept, urgent reports removed, reports mentioning convection, mountain waves or flight in cloud removed, all aircraft classes, weight bins from the maximum take-off weight instead of CWT classes, and alternative break lists.

\subsection{Analysis history and departures from the first plan}
\label{sec:history}
Every analysis in this paper was designed after outcome data had been seen. Only the simulation study has a written plan that predates its code, and that plan was written with the earlier results in hand. A first analysis plan, dated 27 August 2026, was written for a different data source (an incomplete copy of the archive) and a different design: negative-binomial models of monthly counts with external traffic denominators, ERA5 diagnostics at report positions, and break detection by PELT on model residuals with penalty $\log T$ times the residual variance, keeping a detected break only if it lay within three months of a documented event. That plan was not followed. The copy proved incomplete, counts were dominated by reporting volume, and the ERA5 matching was not done (Section~\ref{sec:era5}). Applied to the present break list, its event rule would keep only the May 2020 break. During data preparation, monthly outcome and indicator series were screened with PELT. The detector of the earlier draft was written after that screening; its settings were fixed when the script was first written and not changed later, and its shape comparison was added after the first run. Two independent AI-assisted reviews of the earlier draft, produced with Claude Fable 5.2 (see Use of artificial intelligence), led to a first revised draft: the penalty was recalibrated by the simulation described above, whose plan was committed before its code was written, and the report-source analysis was added after one review's coarse tabulation of source tags was known. A third AI-assisted review, of the first revised draft, led to the present version: the circular within-segment bootstrap for steps, the recognition of tags typed without a space, the center level of the decomposition, the breakdown of untagged reports by center, and the reporting of the composition share as a range.

\section{Results}
\label{sec:results}

\subsection{Naive trends depend on the window and the denominator}
\label{sec:res-naive}
% sources: P2_T20_naive_trends.csv, P2_T26_annual_shares.csv
The MOD+ share of the primary sample is \annShareFirst\% in 2001 and \annShareLast\% in 2025 (Table~\ref{tab:annual}). A linear trend without other time terms gives an odds ratio per decade of \naiveTDaa{} (\naiveTDaaCI) for 2001--2025 (Table~\ref{tab:naive}, Figure~\ref{fig:trends}a). The point estimate is below one in \nNaiveTDptBelow{} of the \nNaiveWin{} windows and the interval excludes one in \nNaiveTDbelow; the exception is 2005--2015, with \naiveTDdd{} (\naiveTDddCI), and for 2003--2019 the interval includes one. For the W\&S ratio the sign changes between windows: \naiveWSdd{} (\naiveWSddCI) for 2005--2015 and \naiveWSee{} (\naiveWSeeCI) for 2015--2025. On the log scale the bootstrap intervals are \naiveWidthMin{} to \naiveWidthMax{} times as wide as the quasi-likelihood intervals, and the Pearson dispersion of the cell models is \naiveDispMin{} to \naiveDispMax.

\begin{table}[tbp]
\centering
\caption{Naive linear trends: odds ratio per decade with nominal 95\% month-block bootstrap interval ($B=999$, moving blocks of \blockLen{} months), from quasi-binomial models with calendar month, altitude band, region and class but no other time terms. In the simulation (Table~\ref{tab:coverage}) such intervals cover the true slope in \covFullPlan\% and \covFullRerun\% of series for the full window (two checks) and in \covWinMin\% to \covWinMax\% for the shorter windows ($\rho=0.5$).}
\label{tab:naive}
\footnotesize
\input{tables/tab_naive}
\end{table}

\subsection{Change points and their calibration}
\label{sec:res-sim}
% sources: P3_S1_null_calibration.csv, P3_S2_scenarios.csv, P3_S4_interval_coverage.csv, P3_S5_slope_bias.csv,
% P2_T11_regimes_frozen.csv, P2_T13_break_sensitivity.csv, P2_T14_break_agreement.csv, P3_S3*.csv
The detector of the earlier draft ($c=3$) finds at least one break in a constant series in \simFalseThree\% of the simulated series at $\rho=\rhoCal$ (Table~\ref{tab:sim}). The calibrated multiplier is $c^\ast=\cStar$, with a false-break rate of \simFalseStar\%; the multiplier needed rises to \cStarSix{} at $\rho=0.6$ and \cStarSeven{} at $\rho=0.7$. On the smooth linear decline the earlier draft's detector finds \simLinBreaksThree{} breaks on average, and the calibrated detector still finds \simLinBreaksStar. A pooled within-segment slope fitted after detection then has a median odds ratio per decade of \simLinORThree{} and \simLinORStar{} for the two detectors, against a true \simTrueOR, so detection absorbs much of a smooth trend into steps. When the truth is steps at the earlier draft's six dates, the calibrated detector recovers the November 2004, May 2009 and May 2020 steps within six months in at least \simRecMin\% of replicates and the November 2006 step in \simRecSix\%. Over the full window, bootstrap intervals for a linear slope cover the true slope in \covMin\% to \covMax\% of the series at $\rho=\rhoCal$ for every block length from 6 to 36 months, short of the nominal 95\%. By the rule of the plan the longest block, \blockLen{} months, is used. The plan checked the full window only. A check added in this revision (Table~\ref{tab:coverage}) repeats it, with \covFullRerun\% coverage for 36-month blocks (it differs from the plan's run only in its random draws and in using $\tau^2$ of the calibrated fit), and extends it to the shorter windows of the trend tables (120 to 276 months), where coverage is \covWinMin\% to \covWinMax\% at $\rho=0.5$ and \covWinSevenMin\% to \covWinSevenMax\% at $\rho=0.7$. The nominal 95\% trend intervals below are therefore \covFullPlan\% to \covFullRerun\% intervals for the full window and close to nominal, or wider than needed, for the shorter windows.

\begin{table}[tbp]
\centering
\caption{Simulation study (design fixed in the simulation plan; \nSimNull{} replicates for the constant mean, 300 otherwise). Constant: share of series with at least one break and mean number of breaks for a constant mean with AR(1) noise of lag-1 autocorrelation $\rho$. Linear decline: true odds ratio \simTrueOR{} per decade; mean number of breaks and median pooled within-segment odds ratio after detection. Spline: smooth curve fitted to the index. Six steps: share of replicates with a break within six months of a true step. $c$: penalty multiplier, $\beta=c\log T$; $c=3$ is the earlier draft's value, $c=\cStar$ the value calibrated at $\rho=\rhoCal$ and $c=\cStarSix$ the value calibrated at $\rho=0.6$. LRV: the earlier draft's long-run-variance variant, $3\log T\,(1+\hat\rho)/(1-\hat\rho)$.}
\label{tab:sim}
\footnotesize
\setlength{\tabcolsep}{4pt}
\input{tables/tab_sim}
\end{table}

\begin{figure}[tbp]
\centering
\includegraphics[width=\textwidth]{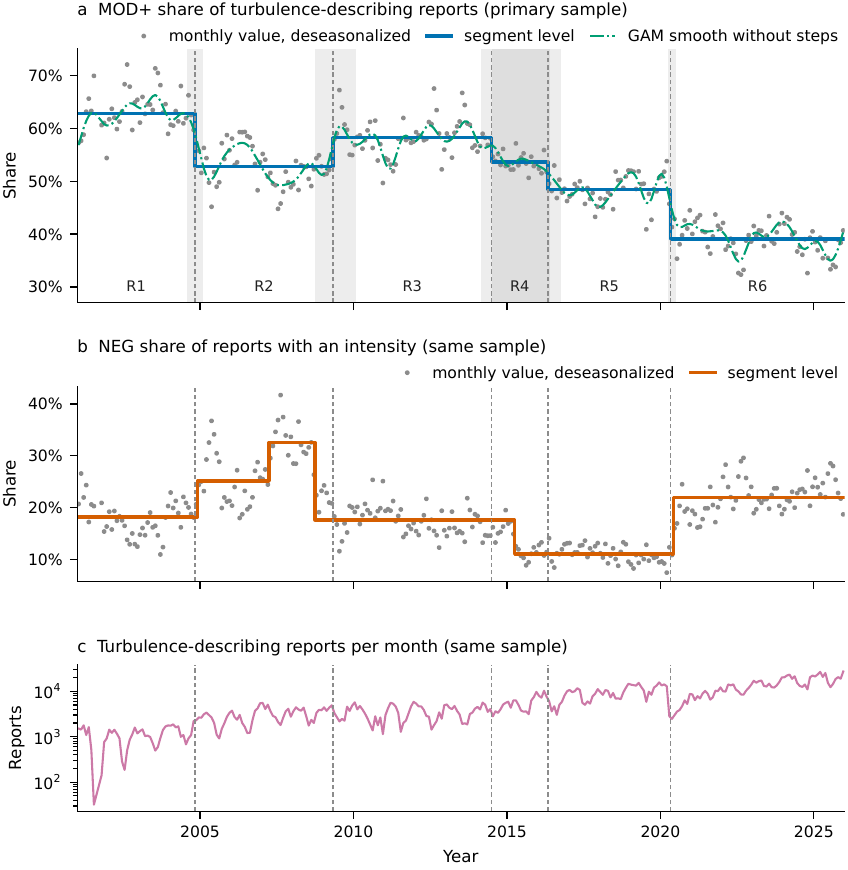}
\caption{(a) Monthly mix-adjusted, deseasonalized MOD+ share of the primary sample (grey points), with the segment levels of the calibrated detector (blue), the 5--95\% break-date bootstrap ranges (shaded) and a GAM smooth of time without steps (green, dash-dot). (b) The NEG share of reports with an intensity, with its own segment levels. (c) Turbulence-describing reports per month (log scale). Dashed lines mark the calibrated breaks.}
\label{fig:regimes}
\end{figure}

On the real primary series the calibrated detector finds \nBreaks{} breaks: \breakList{} (Table~\ref{tab:regimes}, Figure~\ref{fig:regimes}). The earlier draft's November 2006 break is gone. The break-date bootstrap recovers the \breakTwo{} and \breakSix{} breaks within six months in \bfTwo\% and \bfSix\% of replicates, the \breakThree{} break in \bfThree\%, and the \breakFive{} and \breakFour{} breaks in only \bfFive\% and \bfFour\%. These two have overlapping date ranges (\rangeFour{} and \rangeFive) and may be one change cut in two. Near the calibrated penalty the number of breaks changes (Table~\ref{tab:breaksens}): \nBreaksPenFive{} with $5\log T$, \nBreaksPenSeven{} with $7\log T$ (\breakListSeven), \nBreaksPenEight{} with $8\log T$, the penalty calibrated at $\rho=0.6$, and \nBreaksPenTen{} with $10\log T$; with a minimum segment of 24 months the breaks are \sensMinTwentyFour. The calibration is circular. The residual autocorrelation that sets the penalty depends on how many breaks the fit removes: it is \rhoOne{} with the five calibrated breaks and \rhoPenSeven{} with the four breaks of $7\log T$. Five breaks at $\rho\approx0.5$ and four at $\rho\approx0.55$ are therefore both consistent with the rule, and the plan's choice of $\rho=0.5$ rests on a list of flexible fits that left out the 8-df spline ($\rho=\rhoDfEight$), the best of the splines in the shape comparison below. The series has four or five breaks, and the segments R1--R6 are a working partition for the tables, not a finding of five discrete changes. Of the \nBreaks{} breaks, \nAgreeThreeNoUUA{} lie within three months of a break in a non-intensity archive indicator, against \expAgreeThreeNoUUA{} expected by chance ($P=\pAgreeThreeNoUUA$); with the urgent-report shares included the figures are \nAgreeThree, \expAgreeThree{} and $P=\pAgreeThree$.

\begin{table}[tbp]
\centering
\caption{Segments from the calibrated detector for the MOD+ share of the primary sample. Adj.\ MOD+: mean of the monthly mix-adjusted share. Step OR: odds ratio of the step into the segment, from the steps model, with nominal 95\% month-block bootstrap interval ($B=999$; circular blocks inside each segment, Table~\ref{tab:blocks}), which covered the true step in \stepCovMin\% to \stepCovMax\% of simulated series at $\rho=0.5$ (Table~\ref{tab:coverage}). Det.\ freq.: share of break-date bootstrap replicates ($B=\nBootBreaks$) with a break within six months; 5--95\% date: range of the nearest replicate break. The $n$ column omits the \nDroppedReports{} reports of the two months with fewer than 30 reports.}
\label{tab:regimes}
\scriptsize
\setlength{\tabcolsep}{3.5pt}
\input{tables/tab_regimes}
\end{table}

Under the AR(1) BIC the calibrated steps score best (Table~\ref{tab:shape}): a linear trend is \shapeLinDelta{} BIC units behind, a constant level with strongly persistent noise \shapeConstDelta, the best spline (\shapeBestSpline) \shapeSplDelta{} and the piecewise-linear segmentation \shapePwlDelta. The test of steps against smooth change compares the observed BIC advantage of the steps, \shapeDobs, with its distribution under each fitted hypothesis. Under the smooth fit an advantage at least this large occurs in \shapePS\% of simulated series; under the step fit an advantage this small occurs in \shapePJn{} of \nShapeReps{} series (\shapePJ\%; 95\% binomial interval \shapePJlo\% to \shapePJhi\%). The outcome under the rule of the plan is therefore that smooth change is preferred: the test rejects the five-step model and does not reject smooth change. The rejected model is five clean steps with AR(1) noise, not every form of abrupt change: a mixture of one or two abrupt steps with smooth change was not tested, and the center-level data of Section~\ref{sec:res-decomp} point to such a mixture. The BIC weights come from the variance of the step fit, which slightly favours steps, and under the smooth hypothesis the calibrated detector itself finds \shapeHSbreaks{} breaks on average. The breaks of the pooled series therefore mark where the index changes fastest; a smooth decline of the same size yields a similar number of them.

\subsection{Report-source streams}
\label{sec:res-streams}
\begin{figure}[tbp]
\centering
\includegraphics[width=\textwidth]{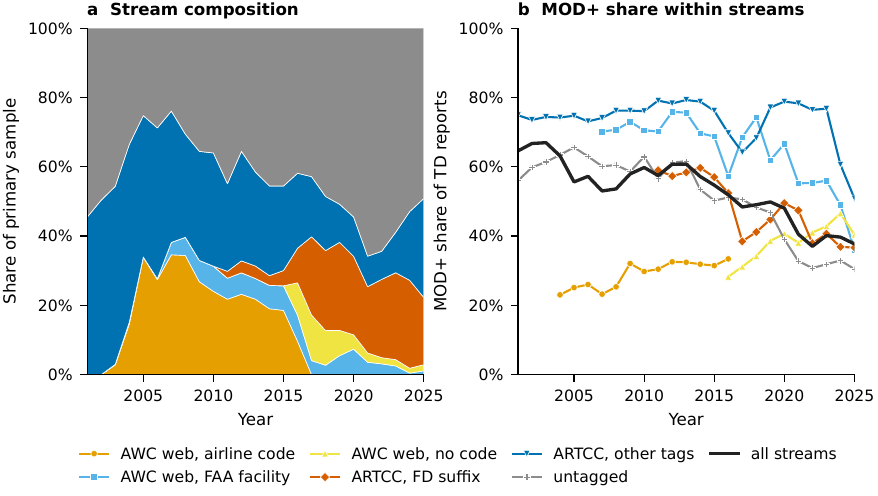}
\caption{(a) Share of each report-source stream in the primary sample, by year. (b) MOD+ share of turbulence-describing reports within each stream (years with at least 500 reports in the stream) and pooled (black). Streams are defined in Section~\ref{sec:streams}.}
\label{fig:streams}
\end{figure}

% sources: P3_T10_stream_annual.csv, P3_T02_tag_table.csv, P3_T16_stable_tags_annual.csv
The mix of streams changes markedly over the 25 years (Figure~\ref{fig:streams}a). Airline submissions through the AWC web form (AWC-A) appear in 2003. Their monthly share of the primary sample rises over a year, from \awcRampA\% in May 2004 to \awcRampB\% in November 2004 and \awcRampC\% in May 2005, and their annual share stays between \awcAshareMin\% and \awcAshareMax\% in 2005--2015. The airline-coded form ends in \awcLastMonth, and the uncoded form (AWC-N) becomes frequent in \awcNoCodeFirst; the NTSB report dates a security breach that took the AWC submission form offline to about mid-June 2016 \citep{ntsb2017pirep}. ARTCC tags with an FD suffix appear in 2011 and make up \artFDshareMin\% to \artFDshareMax\% of the sample from 2017. Untagged reports fall from \untShareFirst\% in 2001 to \untShareMin\% in \untShareMinYear{} and rise to \untShareMax\% in \untShareMaxYear.

The MOD+ shares differ between streams far more than the pooled share changes over time (Figure~\ref{fig:streams}b, Table~\ref{tab:streams}). Airline web submissions report MOD+ in \awcAmodpMin\% to \awcAmodpMax\% of their turbulence-describing reports, ARTCC tags without an FD suffix in \artOmodpMin\% to \artOmodpMax\% of them until 2023. Tags differ even more: among tags with at least 5{,}000 reports, the MOD+ share ranges from \tagLowShare\% for \tagLowName{} to \tagHighShare\% for \tagHighName. Plain tags of four centers with long records (\stableTags) stay between \stableMin\% and \stableMax\% from 2001 to 2015 and decline after 2021. New tag forms at the same centers often arrive with much lower shares: Denver's \texttt{ZDVWC} tag, which appears in 2024, has \zdvwcShare\% against \zdvShare\% for the plain \texttt{ZDV} tag over 2001--2023, and Albuquerque's FD tag \texttt{ZAB/FDCS} falls from \zabfdcsFirst\% in 2015 to \zabfdcsLow\% in 2017 while its volume grows from \zabfdcsNfirst{} to \zabfdcsNlow{} reports a year.

\subsection{Composition and change within sources}
\label{sec:res-decomp}
% sources: P3_T11_decomposition.csv, P3_T11b_decomposition_by_source.csv, P3_T11c_composition_end_years.csv,
% P3_T10b_stream_by_region.csv, P3_T18*_untagged*.csv, P3_T12_stream_breaks.csv, P3_T13_source_adjusted_steps.csv
The decomposition (Table~\ref{tab:decomp}) attributes the fall into the second segment to composition under every definition of a source. The pooled share changes by \decRoneRtwoChange{} percentage points between the first two segments, and composition accounts for \decRoneRtwoComp{} points of it at the stream level, \decRoneRtwoFrac\% of the change; with tags or centers as sources the share is \decRoneRtwoFracThreeMin\% to \decRoneRtwoFracThreeMax\%, and \decRoneRtwoFracPos\% when untagged reports are also split by center. The cause is the arrival of airline web submissions with low MOD+ shares; within streams the share rose slightly. The rise in May 2009 is due to composition at the tag level. The falls of 2014, 2016 and 2020 occur within sources: of the change of \decRfiveRsixChange{} points into the last segment, \decRfiveRsixWithin{} points are within streams and \decRfiveRsixComp{} composition at the stream level.

For the whole period the composition part depends on how a source is defined and on the periods compared. Between the first and the last segment the pooled share changes by \decRoneRsixChange{} points. Composition accounts for \decRoneRsixFrac\% of the change at the stream level and \decRoneRsixFracTag\% at the tag level, but for \decRoneRsixFracCenter\% when the tag forms of one center are pooled, and \decRoneRsixFracPos\% when untagged reports are also split by center. Between the single years 2001 and 2025 the four shares are \decYearsFrac\%, \decYearsFracTag\%, \decYearsFracCenter\% and \decYearsFracPos\%. With a single start year in 2001--2004 and a single end year in 2021--2025, the stream-level share ranges from \decEndMin\% to \decEndMax\% and the center-level share from \decEndMinCenter\% to \decEndMaxCenter\% (Table~\ref{tab:endyears}); the stream-level share drops for the end years 2024 and 2025. In those years Denver's new tag form enlarges the stream of other ARTCC tags from \artOshareA\% of the sample in 2023 to \artOshareB\% in 2025; the stream-level decomposition counts the larger weight of a stream with a high average MOD+ share as composition, and the low share of the new form as change within the stream. The gap between the stream or tag level and the center level is the move of the same centers from plain tags to tag forms with an FD suffix, which the first two levels count as composition. Within centers the MOD+ share fell between the first and the last segment from \ctrZkcA\% to \ctrZkcB\% at Kansas City (ZKC), from \ctrZtlA\% to \ctrZtlB\% at Atlanta (ZTL) and from \ctrZdvA\% to \ctrZdvB\% at Denver (ZDV). Whether a new tag form is a new source or a change of practice at the same source cannot be settled from the archive. The 2004--2005 result holds at every level; the part of the whole-period decline due to composition does not have a single value.

Untagged reports are not a uniform residual (Table~\ref{tab:artcc}). By the ARTCC that holds the report position, they come mostly from centers whose reports carry no tag: in 2020--2025 the untagged share is \untZidLate\% to \untZbwLate\% of the reports in the airspace of Boston, Minneapolis, Chicago and Indianapolis (ZBW, ZMP, ZAU, ZID), \untZnyLate\% to \untZdcLate\% in that of Washington and New York (ZDC, ZNY), and \untZkcLate\% or less at Kansas City, Denver, Memphis, Salt Lake City, Albuquerque and Seattle. The three Midwestern centers ZMP, ZAU and ZID supply \untMidShare\% of the untagged reports of 2014--2025. The streams are therefore unevenly spread over the regions: in 2020--2025 untagged reports make up \untWest\% of the reports in the West, \untCentral\% in the Central region and \untEast\% in the East. The steps of the untagged stream belong to particular centers and dates. The calibrated detector finds breaks in the untagged reports of Chicago (ZAU) in \untBrkZau, of Minneapolis (ZMP) in \untBrkZmp, and of Indianapolis (ZID) in \untBrkZid; at ZID the monthly MOD+ share of untagged reports falls from \zidApr\% in April 2021 to \zidMay\% in May, \zidJun\% in June and \zidAug\% in August, while their number grows from \zidNApr{} in April to \zidNJul{} in July. The northeastern centers have no break in 2020: Washington (ZDC) has one in \untBrkZdc, Cleveland (ZOB) in \untBrkZob, Boston (ZBW) in \untBrkZbw, and the untagged series of New York (ZNY) is long enough only from \untSpanZny. Tagging practice also changes inside centers: at Jacksonville (ZJX) the untagged share rises from \untZjxMid\% in 2010--2014 to \untZjxLate\% in 2020--2025, which the stream-level decomposition counts as composition.

\begin{table}[tbp]
\centering
\caption{Decomposition of the change in the raw MOD+ share of the primary sample (percentage points) into a composition part (Comp.) and a part within sources. Sources are streams, tags, centers (tag forms of one ARTCC pooled; untagged reports one source) and centers with untagged reports split by the ARTCC of the report position. In parentheses: composition as a percentage of the change. Periods are the segments R1--R6 of the calibrated detector (Table~\ref{tab:regimes}) and single years.}
\label{tab:decomp}
\scriptsize
\setlength{\tabcolsep}{3pt}
\input{tables/tab_decomp}
\end{table}

\begin{table}[tbp]
\centering
\caption{Untagged reports by the ARTCC whose airspace holds the report position (a field that IEM fills by a spatial lookup), primary sample, contiguous United States. TD reports: all streams, 2001--2025. Untagged share: share of the center's turbulence-describing reports that carry no tag. MOD+ of untagged: raw share, in years with at least 100 untagged reports. Breaks: calibrated detector ($\beta=\cStar\log T$) on the monthly index of the center's untagged reports, over its longest run of months with at least 30 such reports (centers with at least 60 such months; -- otherwise), with the mean adjusted MOD+ share of each segment in parentheses. Rows are sorted by the untagged share in 2020--2025.}
\label{tab:artcc}
\scriptsize
\setlength{\tabcolsep}{3pt}
\input{tables/tab_artcc}
\end{table}

\begin{figure}[tbp]
\centering
\includegraphics[width=\textwidth]{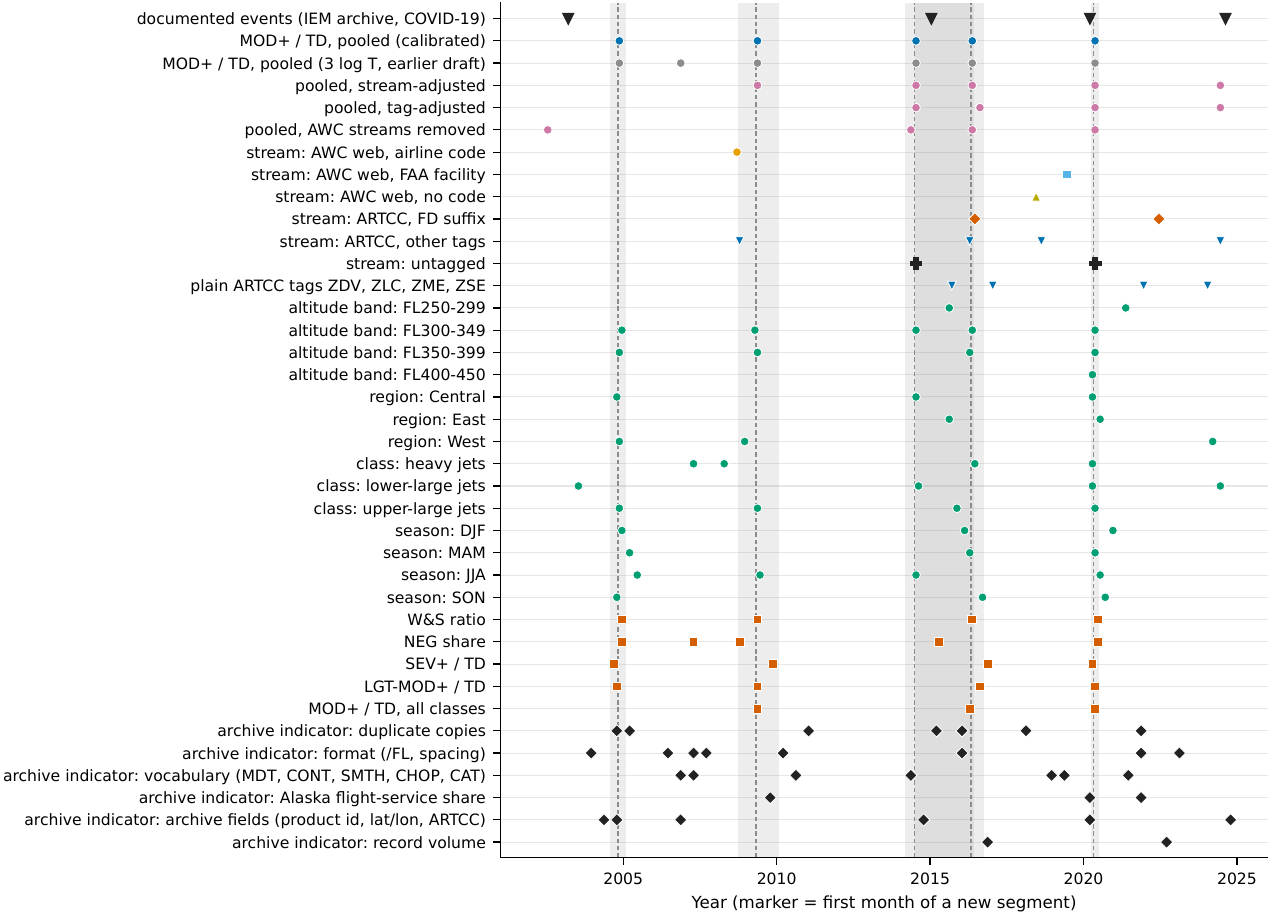}
\caption{Break dates from the calibrated detector in the pooled series (top), the source- and tag-adjusted indices, each report-source stream, each altitude band, region, aircraft class and season, related outcome series (squares), and the non-intensity archive indicators dated during data preparation (diamonds). Triangles mark documented events: the start and end of the IEM backfill, the COVID-19 traffic collapse and the introduction of product identifiers. Vertical lines and shading as in Figure~\ref{fig:regimes}. For the seasonal series the break lies between the previous month of that season and the marked month.}
\label{fig:raster}
\end{figure}

Detection on the adjusted indices and on single streams gives the same picture (Table~\ref{tab:streambreaks}, Figure~\ref{fig:raster}). With stream fixed effects in the index the November 2004 break disappears, and with tag fixed effects the May 2009 break disappears as well. Without the three AWC streams the breaks are \exAWCbreaks. The break of spring 2020 lies in the untagged stream (\untBreaks), the 2016 breaks in the two ARTCC streams (ART-FD \artFDbreaks; ART-O \artObreaks), and a further break in June 2024 in ART-O, where Denver's new tag form arrives. The four plain ARTCC tags with long records show no break before \stableFirstBreak. The step models agree (Table~\ref{tab:srcsteps}). The step odds ratio of \breakTwo{} is \stOrTwoNone{} without source terms, \stOrTwoStream{} with stream fixed effects and \stOrTwoTag{} with tag fixed effects; that of \breakThree{} is \stOrThreeNone, \stOrThreeStream{} and \stOrThreeTag. The later steps become larger with source terms, for \breakSix{} \stOrSixNone, \stOrSixStream{} and \stOrSixTag, because the mix of streams moved toward higher MOD+ shares in those years and partly offset the within-stream decline.

\begin{table}[tbp]
\centering
\caption{Breaks found by the calibrated detector ($\beta=\cStar\log T$) and by the earlier draft's penalty ($3\log T$) in the pooled, adjusted and single-stream indices. Streams are analyzed over their longest run of months with at least 30 reports. $\hat\rho$: residual lag-1 autocorrelation of the calibrated fit; above 0.55 the plan asks for the penalty calibrated at $\rho=0.6$ to be considered as well. Levels: segment levels of the deseasonalized index on the share scale, calibrated detector.}
\label{tab:streambreaks}
\scriptsize
\setlength{\tabcolsep}{3pt}
\input{tables/tab_streambreaks}
\end{table}

\subsection{Trends with and without source terms}
\label{sec:res-within}
\begin{figure}[tbp]
\centering
\includegraphics[width=\textwidth]{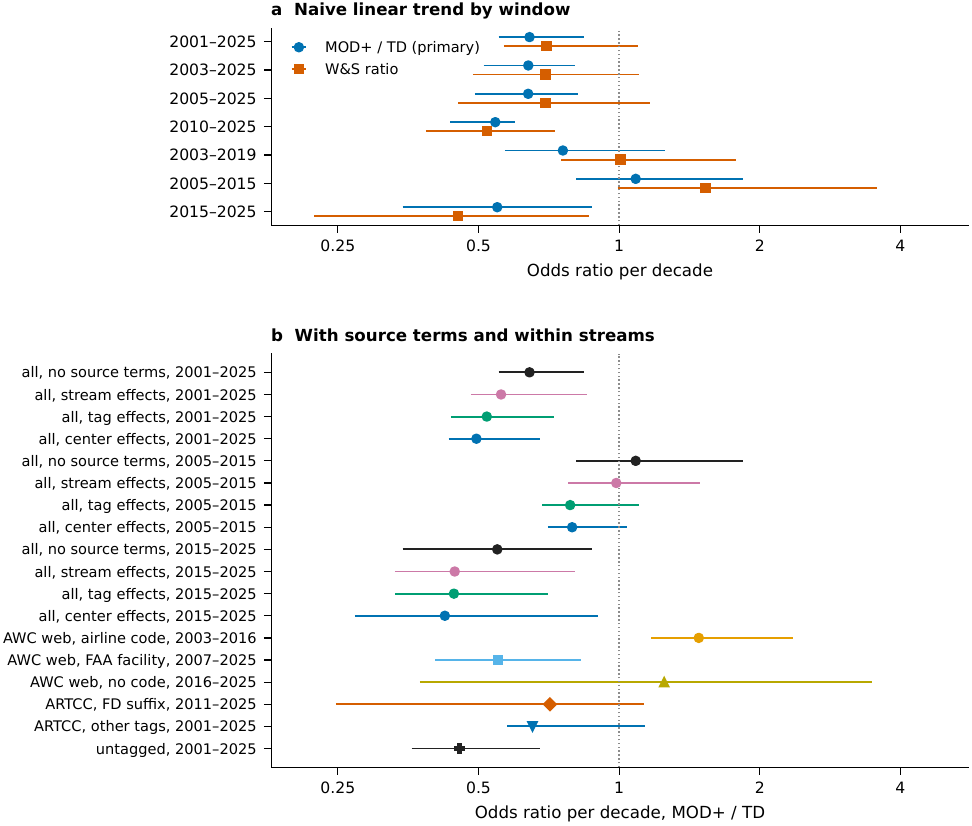}
\caption{(a) Naive linear trends for transport jets by window, for MOD+ among turbulence-describing reports (circles) and among all reports with an intensity (squares, the W\&S ratio). (b) Trends without source terms, with stream, tag and center fixed effects, and within single streams. Bars are nominal 95\% month-block bootstrap intervals, which in the simulation cover the true slope in \covFullPlan\% and \covFullRerun\% of series for the full window and in \covWinMin\% to \covWinMax\% for the shorter windows (Table~\ref{tab:coverage}); arrows mark intervals cut at the panel edge; the dotted line marks an odds ratio of one.}
\label{fig:trends}
\end{figure}

% sources: P3_T14_within_stream_trends.csv, P2_T23_sensitivity.csv, P2_T30_ordinal.csv
The decline remains when source terms are added, and for 2001--2025 it becomes steeper (Table~\ref{tab:trends}, Figure~\ref{fig:trends}b). The odds ratio per decade is \trPoolAA{} (\trPoolAACI) without source terms, \trStreamAA{} (\trStreamAACI) with stream fixed effects, \trTagAA{} (\trTagAACI) with tag fixed effects and \trCenterAA{} (\trCenterAACI) with center fixed effects. That composition accounts for part of the decline between the end segments while source terms make the trend steeper is not a contradiction. The linear trend weights each month by its reports, \shareLateReports\% of which fall in 2015--2025, and in that window the mix moved toward streams with higher MOD+ shares (composition \decLateComp{} points of the \decLateChange{} points from 2015 to 2025). For 2005--2015 the four estimates are \trPoolDD, \trStreamDD, \trTagDD{} and \trCenterDD. Within streams the estimates differ in size and sign: \trUNTspan{} for untagged reports (\trUNTspanWin), \trARTOspan{} for other ARTCC tags (\trARTOspanWin), \trARTFDspan{} for ARTCC tags with an FD suffix (\trARTFDspanWin) and \trAWCAspan{} for airline web submissions (\trAWCAspanWin), a stream that itself mixes airlines with very different MOD+ shares (Table~\ref{tab:tags}). Intervals for streams whose tag mix changes inside the window are very wide; for other ARTCC tags over 2015--2025, where Denver's new tag form arrives in 2024, the interval spans \trARTOlateCI. Four plain ARTCC tags were selected by a volume rule, at least 100 turbulence-describing reports in every year 2003--2019: \stableTags. With tag fixed effects they give \trStableEarly{} (\trStableEarlyCI) for 2003--2019 and \trStableAll{} (\trStableAllCI) for 2001--2025. The pooled within-segment slope of the steps model is \commonPrimOR{} (\commonPrimCI); the simulation shows that such a slope is biased toward one after detection, so it is not interpreted as a trend.

\begin{table}[tbp]
\centering
\caption{Trends with and without source terms: odds ratio per decade of MOD+ among turbulence-describing reports, with nominal 95\% month-block bootstrap interval ($B=999$, moving blocks of \blockLen{} months). Models fitted to the same months share their resamples, so the rows without source terms repeat Table~\ref{tab:naive}. In the simulation such intervals cover the true slope in \covFullPlan\% and \covFullRerun\% of series for the full window (two checks) and in \covWinMin\% to \covWinMax\% for windows of 120 to 276 months ($\rho=0.5$; Table~\ref{tab:coverage}). Center fixed effects: tag forms of one ARTCC pooled, untagged reports split by the ARTCC of the report position. Within-stream rows use the years in which the stream has on average at least 30 reports per month. Plain ARTCC tags: the plain tags with at least 100 turbulence-describing reports in every year 2003--2019.}
\label{tab:trends}
\footnotesize
\input{tables/tab_trends}
\end{table}

\subsection{Sensitivity analyses}
\label{sec:res-sens}
% sources: P3_T15_intensity_rule.csv, P3_T15b_intensity_rule_trends.csv, P2_T15_stratum_breaks.csv, P2_T24_step_by_stratum.csv,
% P2_T12_breaks_all_series.csv, P2_T25_threshold_steps.csv, P2_T31_ordinal_steps.csv, P2_T23_sensitivity.csv
The intensity rule shifts the level and part of the trend. With the first named intensity instead of the maximum, the MOD+ share is \frShareFirst\% in 2001 and \frShareLast\% in 2025, against \annShareFirst\% and \annShareLast\% with the maximum; the gap widens from \frGapFirst{} to \frGapLast{} percentage points, as multi-intensity reports become more frequent. The 2001--2025 trend is \frTrendAA{} (\frTrendAACI) per decade with the first-named rule and \srTrendAA{} (\srTrendAACI) for reports naming a single intensity, against \naiveTDaa{} with the maximum. The calibrated detector finds \frBreaks{} with the first-named rule.

Breaks recur across altitude bands, aircraft classes and seasons, which all streams cover. The \breakSix{} break appears within six months in \stratHitSix{} of the \nStrata{} altitude-band, region, class and season series and the \breakTwo{} break in \stratHitTwo{} (Figure~\ref{fig:raster}). The regions differ, because the streams are unevenly spread over them: in 2020--2025 untagged reports make up \untWest\% of the reports in the West, \untCentral\% in the Central region and \untEast\% in the East. The West, where the stream that carries the 2020 break is almost absent, has no 2020 break and a break in March 2024. Region interactions take \hetRegionDev\% of the deviance of the steps model, against \hetBandDev\%, \hetClassDev\% and \hetSeasonDev\% for altitude band, class and season. The W\&S ratio has breaks at \sbWS, the NEG share at \sbNEG, and the SEV+ share falls from \sevOne\% of turbulence-describing reports in the first segment to \sevLast\% in the last. The \breakSix{} step has odds ratio \thModLast{} at the MOD+ threshold and \thSevLast{} at SEV+, and the ordinal model of the full scale gives \ordFullStepLast{} (\ordFullStepLastCI) for it. The other sensitivity variants change the last step and the pooled within-segment slope little (Table~\ref{tab:sens}).

\section{Discussion}
\label{sec:discussion}

\subsection{What the source tags show}
The archive is a mixture of report-source streams with very different intensity shares, and both the mix and the streams change. Part of the change in the pooled MOD+ share is composition. The fall of 2004--2005 coincides with the year-long rise of airline web submissions, which report MOD+ in about a quarter to a third of their turbulence-describing reports against about three quarters for ARTCC-tagged reports, and the decomposition attributes all or nearly all of it to the changed mix at every definition of a source. How much of the whole-period decline is composition depends on whether a new tag form at a center counts as a new source. The larger part of the decline after 2014 occurs within sources. Inside the ARTCC streams, new tag forms arrive with low shares, and the shares of existing tags fall while their volume grows. Inside the untagged stream, the share falls from \untAnnThirteen\% in 2013 to \untAnnTwentyOne\% in 2021; these reports carry no tag, but their positions show that the falls are concentrated in a few centers and occur at different dates (Section~\ref{sec:res-decomp}). The archive does not say why. A tag whose volume grows several-fold within two years and whose MOD+ share halves at the same time is consistent with a facility that starts entering routine light reports as well as significant ones, but the same data are also consistent with changes in which flights are reported, in avoidance, or in the atmosphere.

Documented changes in PIREP handling fall in the same years as the ARTCC changes. The NTSB's special investigation report on PIREP submission and dissemination, adopted on 29 March 2017, found that controllers did not consistently solicit PIREPs and described FAA and industry efforts of 2014--2016 \citep{ntsb2017pirep}: FAA Information for Operators (InFO) 14011 of 21 August 2014, which asked operators to submit PIREPs directly through the AWC website \citep{faa2014info14011}; a requirement that terminal controllers enter PIREPs into the FAA's AIS-R system themselves from 1 March 2016 instead of passing them to flight service, with PIREPs that could not be entered in time forwarded to the flight data unit of the overlying ARTCC \citep[p.~26]{ntsb2017pirep}; an FAA--controller union outreach campaign from March 2016; and the reopening of the AWC submission form to new users in April 2016 before a security breach took it offline in mid-June 2016. The airline-coded AWC tags end in the month of that breach, and the ARTCC tags with an FD suffix grow from 2016. The report does not discuss the tags. The end of the coded AWC tags and the ARTCC breaks of 2016 fall in the same period; whether any of these measures caused them remains open. The 2020 break of the untagged stream falls in the months of the COVID-19 traffic collapse. Among untagged reports it is carried by three Midwestern centers at different dates, Chicago and Minneapolis in spring 2020 and Indianapolis in May 2021, while Washington, Cleveland and Boston have no break in 2020 (Section~\ref{sec:res-decomp}); whether the traffic collapse caused it remains open.

The breaks of the pooled series recur across altitude bands, seasons and aircraft classes, which all streams cover; across regions they do not, because the streams are unevenly spread over the regions (Section~\ref{sec:res-decomp}). Their abruptness is not established: the simulation shows that the detector cuts a smooth decline of the observed size into four or five steps, and the shape test of the plan rejects the five-step model and does not reject smooth change. The pooled series is better read as a smooth decline made up of changes in the mix and of changes within sources whose causes are not identified, with some faster changes: the 2004--2005 ramp of airline web submissions, the 2016 ARTCC changes and center-level steps among untagged reports. The SEV+ share falls from \sevOne\% to \sevLast\% of turbulence-describing reports, opposite in direction to the reanalysis increases in severe CAT \citep{prosser2023evidence}; raw PIREP shares and reanalysis diagnostics measure different things.

\subsection{Relation to earlier work}
\citet{wolff2008climatology} used the W\&S ratio (their MOG/total ratio) to handle traffic bias in a 12-year record and found that null and moderate-or-greater reports were consistent among nearby aircraft. Over 25 years the same ratio depends on the NEG share and on the stream mix, both of which change. Their observation of an increasing ratio over 1994--2005 cannot be compared directly with the present series, because their archive (NCAR's collection from the NWS Family of Services) differs from IEM's. \citet{prosser2023evidence} and the climate-model studies \citep{williams2017increased,storer2017global} concern the atmosphere; the present results are compatible with them, because uncalibrated PIREP shares measure reporting together with the atmosphere. \citet{kaluza2026climatology} worked with automated EDR reports, which avoid verbal reporting but have their own downlink biases and a short record. \citet{rodgers2026clearair} and \citet{rodrigueznazario2025invisible} drew on the same IEM archive, and any trend read from it includes the composition and within-stream changes documented here. \citet{tenenbaum2022aircraft} warned that aircraft observations reflect changing operational procedures; the report-source streams of the PIREP archive are an example.

\subsection{Guidance for users of PIREPs in climate work}
\label{sec:guidance}
\begin{enumerate}
\item Count reports, not records. Exact duplicates make up about half of the records before March 2005 and half of those of January 2015; de-duplicate on the report text and on time, aircraft, level and station.
\item Decode the /TB group with a tested parser. Spelling variants (MDT, SVR, SMTH), ranges (LGT-MOD) and multi-layer groups change the cruise MOD+ share by up to \kwMaxGap{} percentage points in a year (\kwMaxGapYear), and a keyword rule produces a spurious trend. State the rule for reports that name several intensities.
\item Read the altitude from the report text. The archive's level field is empty for a format that was common in 2003--2007.
\item Classify reports by source tag and report results by stream. Airline web submissions, the ARTCC streams and untagged reports differ in MOD+ share by a factor of up to \streamRatio, and their mix changes. Split untagged reports by the center that holds the report position.
\item Calibrate change-point penalties for the autocorrelation of the series, report how the number of breaks changes with the penalty, and test steps against smooth change before reading the breaks as discrete changes.
\item Report both denominators. The NEG share changes on its own schedule, so the W\&S ratio and the share among turbulence-describing reports can move differently.
\item Treat report counts as a measure of reporting volume. Counts per flight or per flight hour need an exposure model and still confound reporting propensity and avoidance.
\item Use PIREPs as a sampler and a calibration target for an atmospheric record, not as the trend outcome itself.
\item Hash and keep the download. The archive is reprocessed, and a later download will differ.
\end{enumerate}

\subsection{Calibration against an atmospheric record}
\label{sec:era5}
An independent atmospheric record at the report positions could separate reporting from the atmosphere. ERA5 \citep{hersbach2020era5} is freely available, and matching it to the archive is a separate study with its own design and validation, outside the scope of this paper. Such a study would (i) match each cruise report, including NEG and LGT reports, to ERA5 at the nearest hour and position and compute CAT diagnostics there (vertical wind shear, Richardson number and the \citet{ellrod1992objective} index among others); (ii) fit $P(\text{MOD+}\mid D,\text{stream},\text{class},\text{period})$ with $D$ the diagnostic and test whether only the intercept differs between streams and periods; and (iii) estimate the trend in $D$ sampled at report and at traffic positions, which measures the atmospheric change that aircraft fly through. The streams defined here would enter such a model as strata.

\section{Limitations}
\label{sec:limits}
The causes of the changes are not identified. The source classification rests on tag forms whose meaning is documented only for \texttt{AWC-WEB}. Untagged reports are a residual that mixes sources: most come from the airspace of centers that do not tag their reports, and the report position separates them by center (Table~\ref{tab:artcc}), but not by the facility that entered them. When copies of one report carry different tags, the stream is that of the copy kept by the de-duplication. FAA, flight-service and airline documentation was not searched systematically beyond the NTSB report and the FAA circulars cited. The detector was calibrated for an AR(1) noise model at one autocorrelation, chosen from the data; longer memory would call for a higher penalty. In the simulation the nominal 95\% trend intervals cover \covFullPlan\% to \covFullRerun\% of the time over the full window and the step intervals \stepCovMin\% to \stepCovMax\% at $\rho=0.5$, less at higher autocorrelation, and both checks assume that index-level coverage carries over to the cell-level models. The break lists depend on the detection settings, and the trend intervals are conditional on the break list where breaks enter the model. The sample grows about \volRatio-fold from 2001 to 2025, and the last segment holds \lastSegShare\% of the primary sample, so pooled estimates are dominated by recent years.

The analysis has no exposure denominator, so reporting propensity, avoidance and traffic routing are not separated from the atmosphere; avoidance itself depends on operational forecasts such as the Graphical Turbulence Guidance \citep{sharman2006integrated}. Turbulence at cruise has several sources, including jet-stream shear, mountain waves and convection \citep{sharman2012sources}, and a CAT subset cannot be defined from the report text: few reports mention convection, and the context filter removes only those that do. The altitude is the report's /FL level, and a turbulence layer given in the /TB group can lie elsewhere. Positions are decoded from navaid, radial and distance without magnetic variation, so region assignments near boundaries are approximate. The aircraft lookup is a 2024 snapshot; retired types such as the Fokker 100 and the MD-10 are missing from it, and CWT categories are wake categories, not market categories. IEM describes the archive as incomplete, the 2003--2015 backfill has limited confidence, and 2001 has data gaps. The code was written and run, and the manuscript drafted, by an AI assistant under the author's direction (see the statement below); the code, the tables, the simulation plan and the commit log are deposited \citep{kolomiiets2026deposit} so that every step can be checked.

\section{Conclusions}
The U.S.\ PIREP archive mixes report-source streams whose composition and tagging change over time. The MOD+ share of turbulence-describing cruise reports from transport jets falls from \annShareFirst\% to \annShareLast\% over 2001--2025. The changing mix of sources accounts for \decRoneRtwoFracMin\% to \decRoneRtwoFracMax\% of the fall in 2004--2005, however a source is defined. For the whole period its part depends on that definition and on the years compared: \decEndMin\% to \decEndMax\% of the change between single start and end years when sources are streams, and \decEndMinCenter\% to \decEndMaxCenter\% when the tag forms of each center are pooled. The rest occurs within sources, often center by center and often when a tag's volume changes. Trend estimates therefore depend on the window, the denominator and the source mix. A change-point detector calibrated for autocorrelation finds four or five breaks, and the shape test of the simulation plan rejects the five-step model and does not reject smooth change. Each of these estimates mixes reporting with the atmosphere, so none can be read as a measure of atmospheric change. The archive can contribute to that question as a sampler and a calibration target, with streams and centers as strata, once it is matched to an independent atmospheric record.

\section*{Data and code availability}
The PIREP records are from the Iowa Environmental Mesonet PIREP service \citep{iem2026pireps}, used under its public-domain terms with attribution to the Iowa Environmental Mesonet of Iowa State University \citep{iem2026disclaimer}. The raw archive is publicly available from that service; the monthly files used here were downloaded on 30 November 2026. The aircraft lookup uses the FAA Aircraft Characteristics Database, October 2024 release \citep{faa2024acd}. The deposit that accompanies this paper \citep{kolomiiets2026deposit} holds the monthly cell tables from which every model is fitted, by stream, by tag and by ARTCC of the report position; all output tables behind the numbers, tables and figures; the download manifest with the request and the SHA-256 hash of every monthly file; the analysis code (download, parser and source classifier with their unit tests, de-duplication, aircraft lookup and alias table, change-point detection and its calibration, models, figures and the script that writes every number in this paper); the simulation plan; and the commit log of the project repository. IEM reprocesses the archive, so a new download may not reproduce the hashes; comparing them with the manifest shows which months changed. The analysis used Python with DuckDB \citep{raasveldt2019duckdb}, statsmodels \citep{seabold2010statsmodels} and ruptures \citep{truong2020selective}, and R with MASS \citep{venables2002modern} and mgcv \citep{wood2011fast}.

\section*{Funding}
This work received no funding.

\section*{Competing interests}
The author operates FlightFinder (himaxym.com), a flight-information website that uses public aviation data. FlightFinder received no funding for this work, and no FlightFinder data are used in this paper.

\section*{Use of artificial intelligence}
Anthropic's Claude, used through Claude Code, wrote and ran the data-processing and analysis code and drafted the manuscript under the author's direction. This included downloading and hashing the archive, the parser and its tests, the aircraft lookup, the report-source classifier and its tests, the change-point detection, the simulation study and its written plan, the trend models, the figures, the reference checks against Crossref, and reading the cited studies and documents to check the statements made about them. All of this work, from the first data processing through the earlier draft and its two revisions, was carried out by Claude Code agents running Claude Opus 5.5. Three independent AI-assisted reviews, commissioned by the author, were produced with Claude Fable 5.2 before submission: two of the earlier draft, one of the science and one of the form and references, and one of the first revised draft. Each revision responded to the reviews that preceded it (Section~\ref{sec:history}). No human peer review has taken place. The author reviewed the AI-assisted output and the final manuscript, verified the claims presented, and remains fully responsible for the accuracy, integrity and original content of the article.

\section*{Acknowledgements}
The Iowa Environmental Mesonet at Iowa State University maintains the PIREP archive and publishes the code of its decoder.

\bibliographystyle{plainnat}
\bibliography{refs}

\appendix
\setcounter{table}{0}
\renewcommand{\thetable}{A\arabic{table}}
\setcounter{figure}{0}
\renewcommand{\thefigure}{A\arabic{figure}}
\section{Supplementary tables and figure}
\begin{figure}[htbp]
\centering
\includegraphics[width=0.62\textwidth]{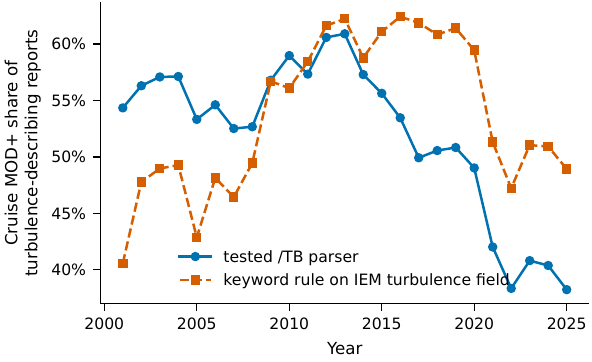}
\caption{Cruise MOD+ share of turbulence-describing reports (all aircraft, all regions), from the tested parser used here and from a keyword rule applied to IEM's turbulence field.}
\label{fig:parser}
\end{figure}

% sources: P3_T02_tag_table.csv, P2_T13_break_sensitivity.csv, P2_T12_breaks_all_series.csv, P3_S3_shape_comparison.csv,
% P3_T13_source_adjusted_steps.csv, P2_T19_bootstrap_blocks.csv, P2_T23_sensitivity.csv, P2_T26_annual_shares.csv
Table~\ref{tab:tags} lists the most frequent tags. Table~\ref{tab:breaksens} gives the breaks under alternative detection settings and for other series, Table~\ref{tab:shape} the shape comparison, Table~\ref{tab:srcsteps} the step odds ratios with and without source terms, Table~\ref{tab:blocks} the bootstrap blocks per segment, Table~\ref{tab:coverage} the simulated coverage of the bootstrap intervals, Table~\ref{tab:endyears} the composition share for single start and end years, Table~\ref{tab:sens} the other sensitivity variants and Table~\ref{tab:annual} the annual shares of the primary sample. Figure~\ref{fig:parser} compares the parser with a keyword rule.

\begin{table}[htbp]
\centering
\caption{The most frequent source tags in the primary sample (at least \tagTabMin{} turbulence-describing reports). Years: first and last year with reports in the primary sample. MOD+: share of MOD+ among the tag's turbulence-describing reports. Example: the tag as written at the end of a report.}
\label{tab:tags}
\scriptsize
\setlength{\tabcolsep}{3pt}
\input{tables/tab_tags}
\end{table}

\begin{table}[htbp]
\centering
\caption{Break detection under alternative settings and for other series (primary sample unless stated). $c$: penalty multiplier, $\beta = c\log T$. $\hat\rho$: residual lag-1 autocorrelation of the fit.}
\label{tab:breaksens}
\scriptsize
\input{tables/tab_breaksens}
\end{table}

\begin{table}[htbp]
\centering
\caption{Shape comparison on the primary index under heteroscedastic AR(1) errors. $k$: parameters, including 11 seasonal terms, each break location, the autocorrelation and the scale. $\hat\rho$: maximum-likelihood lag-1 autocorrelation. $\Delta$BIC: difference from the best model.}
\label{tab:shape}
\scriptsize
\input{tables/tab_shape}
\end{table}

\begin{table}[htbp]
\centering
\caption{Step odds ratios at the calibrated breaks without source terms, with stream fixed effects and with tag fixed effects (nominal 95\% month-block bootstrap intervals, $B=999$, circular blocks inside each segment; the column without source terms repeats Table~\ref{tab:regimes}). Remaining: log-odds step as a percentage of the step without source terms.}
\label{tab:srcsteps}
\scriptsize
\input{tables/tab_srcsteps}
\end{table}

\begin{table}[htbp]
\centering
\caption{Circular blocks per segment in the step-model bootstrap: a quarter of the segment, at least 6 and at most \blockLen{} months. Distinct resamples: upper bound on the number of different month sequences, (segment months)$^{\text{blocks}}$.}
\label{tab:blocks}
\scriptsize
\input{tables/tab_blocks}
\end{table}

\begin{table}[htbp]
\centering
\caption{Simulated coverage of nominal 95\% month-block bootstrap intervals, in percent of 500 series (\texttt{24\_bootstrap\_checks.py}; the first trend row is the full-window check of the simulation plan). Index-level fits with the observed sampling variances, $\tau^2$ of the primary fit and AR(1) noise with lag-1 autocorrelation $\rho$; 299 resamples per series. Trend slope: linear truth, moving blocks of 36 or 12 months across a window of the given length (months of the primary index). Steps: truth either the linear decline or steps at the calibrated breaks; coverage of the five steps conditional on the break list, as mean and range over steps and both truths. Misses own estimate: share of intervals that exclude the step estimated from the same series.}
\label{tab:coverage}
\scriptsize
\input{tables/tab_coverage}
\end{table}

\begin{table}[htbp]
\centering
\caption{Share of the change in the raw MOD+ share between a single start year and a single end year that the decomposition attributes to composition, in percent, with sources defined as streams and, in parentheses, as centers (tag forms of one ARTCC pooled).}
\label{tab:endyears}
\scriptsize
\input{tables/tab_endyears}
\end{table}

\begin{table}[htbp]
\centering
\caption{Sensitivity of the pooled within-segment slope (odds ratio per decade; biased toward one after detection, Section~\ref{sec:res-sim}) and of the last step. Nominal 95\% month-block bootstrap intervals ($B=999$, circular blocks inside each segment). $n$: reports in the denominator.}
\label{tab:sens}
\scriptsize
\setlength{\tabcolsep}{4pt}
\input{tables/tab_sensitivity}
\end{table}

\begin{table}[htbp]
\centering
\caption{Annual shares of the primary sample (percent). TD: turbulence-describing. W\&S ratio: MOD+ among all reports with an intensity.}
\label{tab:annual}
\scriptsize
\input{tables/tab_annual}
\end{table}

\end{document}

%% file: numbers.tex
\newcommand{\nRawFiles}{310}% memo_numbers.csv
\newcommand{\nRawRecords}{15{,}964{,}131}% memo_numbers.csv
\newcommand{\nRecordsTwoK}{14{,}929{,}358}% P3_T20_corpus_numbers.csv
\newcommand{\nBodyUnique}{13{,}475{,}021}% memo_numbers.csv
\newcommand{\nReports}{12{,}363{,}876}% P3_T20_corpus_numbers.csv
\newcommand{\pctDupRemoved}{17.2}% P3_T20_corpus_numbers.csv
\newcommand{\nUA}{15{,}502{,}957}% P3_T20_corpus_numbers.csv
\newcommand{\nUUA}{460{,}740}% P3_T20_corpus_numbers.csv
\newcommand{\nNoType}{434}% P3_T20_corpus_numbers.csv
\newcommand{\nZeroDaysTwoKOne}{129}% memo_numbers.csv
\newcommand{\nTBGroups}{6{,}649{,}947}% P3_T20_corpus_numbers.csv
\newcommand{\pctTBok}{99.12}% P3_T20_corpus_numbers.csv
\newcommand{\pctTBunspec}{0.46}% P3_T20_corpus_numbers.csv
\newcommand{\pctTBunparsed}{0.41}% P3_T20_corpus_numbers.csv
\newcommand{\nAltMissOwn}{1{,}918{,}928}% P3_T20_corpus_numbers.csv
\newcommand{\nAltMissIem}{2{,}184{,}124}% P3_T20_corpus_numbers.csv
\newcommand{\nMultiInt}{431{,}241}% P3_T20_corpus_numbers.csv
\newcommand{\nTDall}{4{,}640{,}303}% P3_T20_corpus_numbers.csv
\newcommand{\nMaxNotFirst}{324{,}321}% P3_T20_corpus_numbers.csv
\newcommand{\nNegRange}{210}% P3_T20_corpus_numbers.csv
\newcommand{\nIcingTB}{340}% P3_T20_corpus_numbers.csv
\newcommand{\nLtgChop}{58}% P3_T20_corpus_numbers.csv
\newcommand{\pctDupEarly}{52}% P3_T20_corpus_numbers.csv
\newcommand{\pctDupFirst}{67}% P3_T20_corpus_numbers.csv
\newcommand{\pctDupMidMin}{1.0}% P3_T20_corpus_numbers.csv
\newcommand{\pctDupMidMax}{2.7}% P3_T20_corpus_numbers.csv
\newcommand{\pctDupLateMax}{1.3}% P3_T20_corpus_numbers.csv
\newcommand{\pctDupJan}{49}% P3_T20_corpus_numbers.csv
\newcommand{\pidShareMid}{31}% P3_T20_corpus_numbers.csv
\newcommand{\pidKkciN}{24{,}384}% P3_T20_corpus_numbers.csv
\newcommand{\pidKkciAwc}{24{,}372}% P3_T20_corpus_numbers.csv
\newcommand{\pidOtherN}{1{,}613{,}164}% P3_T20_corpus_numbers.csv
\newcommand{\pidOtherAwc}{122}% P3_T20_corpus_numbers.csv
\newcommand{\pidShareLate}{0.3}% P3_T20_corpus_numbers.csv
\newcommand{\nConflictGroups}{6{,}559}% memo_numbers.csv
\newcommand{\nMultiGroups}{1{,}120{,}168}% memo_numbers.csv
\newcommand{\kwShareA}{40.6}% T17_naive_vs_parser.csv
\newcommand{\kwShareB}{62.4}% T17_naive_vs_parser.csv
\newcommand{\psShareA}{54.3}% T17_naive_vs_parser.csv
\newcommand{\psShareB}{53.5}% T17_naive_vs_parser.csv
\newcommand{\kwMaxGap}{13.8}% T17_naive_vs_parser.csv
\newcommand{\kwRelInc}{54}% T17_naive_vs_parser.csv (2016 vs 2001, keyword rule)
\newcommand{\kwMaxGapYear}{2001}% T17_naive_vs_parser.csv
\newcommand{\nTests}{61}% P2_T00_tests.csv
\newcommand{\nSrcTests}{57}% P2_T00_tests.csv
\newcommand{\nCruiseConus}{3{,}060{,}769}% P2_T03_sample_flow.csv
\newcommand{\nCruiseConusOK}{2{,}776{,}558}% P2_T03_sample_flow.csv
\newcommand{\nCruiseConusTD}{2{,}186{,}792}% P2_T03_sample_flow.csv
\newcommand{\nTransportTD}{1{,}922{,}573}% P2_T03_sample_flow.csv
\newcommand{\nACDtypes}{388}% P2_T01_acclass_coverage.csv
\newcommand{\pctACexact}{90.55}% P2_T01_acclass_coverage.csv
\newcommand{\pctACalias}{6.50}% P2_T01_acclass_coverage.csv
\newcommand{\pctACunmatched}{2.94}% P2_T01_acclass_coverage.csv
\newcommand{\pctACupper}{64.5}% P2_T01_acclass_coverage.csv
\newcommand{\nAliases}{49}% analysis/aircraft_alias.csv
\newcommand{\nFSSprim}{4}% P3_T01_stream_by_year.csv
\newcommand{\cStar}{6}% P3_S0_calibrated_settings.csv
\newcommand{\cStarSix}{8}% P3_S0_calibrated_settings.csv
\newcommand{\cStarSeven}{12}% P3_S0_calibrated_settings.csv
\newcommand{\rhoCal}{0.5}% P3_S0_calibrated_settings.csv
\newcommand{\blockLen}{36}% P3_S0_calibrated_settings.csv
\newcommand{\simTrueOR}{0.66}% P3_S0_calibrated_settings.csv
\newcommand{\tauSqFirst}{0.0106}% P3_S0_calibrated_settings.csv
\newcommand{\nSimNull}{1{,}000}% P3_S0_calibrated_settings.csv
\newcommand{\nShapeReps}{300}% P3_S3b_shape_test.csv
\newcommand{\simFalseThree}{51}% P3_S1_null_calibration.csv
\newcommand{\simFalseStar}{4.6}% P3_S1_null_calibration.csv
\newcommand{\simLinBreaksThree}{5.7}% P3_S2_scenarios.csv
\newcommand{\simLinBreaksStar}{4.1}% P3_S2_scenarios.csv
\newcommand{\simRecMin}{93}% P3_S2_scenarios.csv
\newcommand{\simRecSix}{23}% P3_S2_scenarios.csv
\newcommand{\simLinORThree}{0.92}% P3_S5_slope_bias.csv
\newcommand{\simLinORStar}{0.84}% P3_S5_slope_bias.csv
\newcommand{\covMin}{89}% P3_S4_interval_coverage.csv
\newcommand{\covMax}{91}% P3_S4_interval_coverage.csv
\newcommand{\covFullPlan}{90}% P3_S4_interval_coverage.csv (block length of the paper)
\newcommand{\stepCovOld}{67}% P3_S6b_step_bootstrap_choice.csv
\newcommand{\stepOutOld}{4.7}% P3_S6b_step_bootstrap_choice.csv
\newcommand{\stepCovMean}{87}% P3_S6b_step_bootstrap_choice.csv
\newcommand{\stepCovMin}{82}% P3_S6_step_interval_coverage.csv
\newcommand{\stepCovMax}{95}% P3_S6_step_interval_coverage.csv
\newcommand{\stepCovSevenMin}{71}% P3_S6_step_interval_coverage.csv
\newcommand{\stepCovSevenMax}{92}% P3_S6_step_interval_coverage.csv
\newcommand{\covWinMin}{92}% P3_S7_trend_coverage_by_window.csv
\newcommand{\covWinMax}{97}% P3_S7_trend_coverage_by_window.csv
\newcommand{\covWinSevenMin}{90}% P3_S7_trend_coverage_by_window.csv
\newcommand{\covWinSevenMax}{98}% P3_S7_trend_coverage_by_window.csv
\newcommand{\covFullRerun}{94}% P3_S7_trend_coverage_by_window.csv
\newcommand{\rhoDfEight}{0.60}% P2_T18_shape_comparison.csv (earlier draft)
\newcommand{\nBreaks}{five}% P2_T11_regimes_frozen.csv
\newcommand{\breakList}{November 2004, May 2009, July 2014, May 2016 and May 2020}% P2_T11_regimes_frozen.csv
\newcommand{\nDroppedReports}{20}% P2_T03_sample_flow.csv, P2_T11_regimes_frozen.csv
\newcommand{\rhoOne}{0.50}% P2_T17_detection_settings.csv
\newcommand{\nBootBreaks}{500}% P2_T17_detection_settings.csv
\newcommand{\breakTwo}{November 2004}% P2_T11_regimes_frozen.csv
\newcommand{\bfTwo}{99}% P2_T11_regimes_frozen.csv (bootstrap, percent)
\newcommand{\breakThree}{May 2009}% P2_T11_regimes_frozen.csv
\newcommand{\bfThree}{84}% P2_T11_regimes_frozen.csv (bootstrap, percent)
\newcommand{\breakFour}{July 2014}% P2_T11_regimes_frozen.csv
\newcommand{\bfFour}{47}% P2_T11_regimes_frozen.csv (bootstrap, percent)
\newcommand{\breakFive}{May 2016}% P2_T11_regimes_frozen.csv
\newcommand{\bfFive}{58}% P2_T11_regimes_frozen.csv (bootstrap, percent)
\newcommand{\breakSix}{May 2020}% P2_T11_regimes_frozen.csv
\newcommand{\bfSix}{100}% P2_T11_regimes_frozen.csv (bootstrap, percent)
\newcommand{\lastSegShare}{48}% P2_T11_regimes_frozen.csv
\newcommand{\sensMinTwentyFour}{November 2004, May 2009, April 2016 and May 2020}% P2_T13_break_sensitivity.csv
\newcommand{\nBreaksPenFive}{five}% P2_T13_break_sensitivity.csv
\newcommand{\nBreaksPenSeven}{four}% P2_T13_break_sensitivity.csv
\newcommand{\rhoPenSeven}{0.55}% P2_T13_break_sensitivity.csv
\newcommand{\nBreaksPenTen}{three}% P2_T13_break_sensitivity.csv
\newcommand{\breakListSeven}{November 2004, May 2009, September 2015 and May 2020}% P2_T13_break_sensitivity.csv
\newcommand{\nBreaksPenEight}{four}% P2_T13_break_sensitivity.csv
\newcommand{\rangeFour}{March 2014 to May 2016}% P2_T11_regimes_frozen.csv
\newcommand{\rangeFive}{July 2014 to September 2016}% P2_T11_regimes_frozen.csv
\newcommand{\nAgreeThree}{four}% P2_T14_break_agreement.csv
\newcommand{\expAgreeThree}{2.6}% P2_T14_break_agreement.csv
\newcommand{\pAgreeThree}{0.23}% P2_T14_break_agreement.csv (binomial tail, independence)
\newcommand{\nAgreeThreeNoUUA}{three}% P2_T14_break_agreement.csv
\newcommand{\expAgreeThreeNoUUA}{2.6}% P2_T14_break_agreement.csv
\newcommand{\pAgreeThreeNoUUA}{0.54}% P2_T14_break_agreement.csv (binomial tail, independence)
\newcommand{\nIndicators}{16}% T13_breaks.csv
\newcommand{\shapeLinDelta}{3.4}% P3_S3_shape_comparison.csv
\newcommand{\shapeConstDelta}{5.4}% P3_S3_shape_comparison.csv
\newcommand{\shapePwlDelta}{5.3}% P3_S3_shape_comparison.csv
\newcommand{\shapeBestSpline}{df $=$ 8}% P3_S3b_shape_test.csv
\newcommand{\shapeSplDelta}{7.1}% P3_S3_shape_comparison.csv
\newcommand{\shapeDobs}{7.1}% P3_S3b_shape_test.csv
\newcommand{\shapePS}{19}% P3_S3b_shape_test.csv
\newcommand{\shapePJ}{1}% P3_S3b_shape_test.csv
\newcommand{\shapePJn}{three}% P3_S3b_shape_test.csv
\newcommand{\shapePJlo}{0.2}% P3_S3b_shape_test.csv (exact binomial interval)
\newcommand{\shapePJhi}{2.9}% P3_S3b_shape_test.csv (exact binomial interval)
\newcommand{\shapeHSbreaks}{4.7}% P3_S3b_shape_test.csv
\newcommand{\naiveTDaa}{0.64}% P2_T20_naive_trends.csv
\newcommand{\naiveTDaaCI}{0.55--0.84}% P2_T20_naive_trends.csv
\newcommand{\naiveTDdd}{1.09}% P2_T20_naive_trends.csv
\newcommand{\naiveTDddCI}{0.81--1.84}% P2_T20_naive_trends.csv
\newcommand{\naiveWSdd}{1.53}% P2_T20_naive_trends.csv
\newcommand{\naiveWSddCI}{0.99--3.56}% P2_T20_naive_trends.csv
\newcommand{\naiveWSee}{0.45}% P2_T20_naive_trends.csv
\newcommand{\naiveWSeeCI}{0.22--0.86}% P2_T20_naive_trends.csv
\newcommand{\nNaiveTDbelow}{five}% P2_T20_naive_trends.csv
\newcommand{\nNaiveTDptBelow}{six}% P2_T20_naive_trends.csv
\newcommand{\nNaiveWin}{seven}% P2_T20_naive_trends.csv
\newcommand{\naiveWidthMin}{10}% P2_T20_naive_trends.csv
\newcommand{\naiveWidthMax}{46}% P2_T20_naive_trends.csv
\newcommand{\naiveDispMin}{2.2}% P2_T20_naive_trends.csv
\newcommand{\naiveDispMax}{10.1}% P2_T20_naive_trends.csv
\newcommand{\annShareFirst}{64.6}% P2_T26_annual_shares.csv
\newcommand{\annShareLast}{37.7}% P2_T26_annual_shares.csv
\newcommand{\volRatio}{25}% P2_T26_annual_shares.csv
\newcommand{\awcAshareMin}{19}% P3_T10_stream_annual.csv
\newcommand{\awcAshareMax}{35}% P3_T10_stream_annual.csv
\newcommand{\artFDshareMin}{19}% P3_T10_stream_annual.csv
\newcommand{\artOshareA}{12}% P3_T10_stream_annual.csv
\newcommand{\artOshareB}{29}% P3_T10_stream_annual.csv
\newcommand{\artFDshareMax}{25}% P3_T10_stream_annual.csv
\newcommand{\untShareFirst}{55}% P3_T10_stream_annual.csv
\newcommand{\untShareMin}{24}% P3_T10_stream_annual.csv
\newcommand{\untShareMinYear}{2007}% P3_T10_stream_annual.csv
\newcommand{\untShareMax}{66}% P3_T10_stream_annual.csv
\newcommand{\untShareMaxYear}{2021}% P3_T10_stream_annual.csv
\newcommand{\awcAmodpMin}{23}% P3_T10_stream_annual.csv
\newcommand{\awcAmodpMax}{33}% P3_T10_stream_annual.csv
\newcommand{\artOmodpMin}{64}% P3_T10_stream_annual.csv
\newcommand{\artOmodpMax}{79}% P3_T10_stream_annual.csv
\newcommand{\untAnnThirteen}{61.6}% P3_T10_stream_annual.csv
\newcommand{\untAnnTwentyOne}{32.8}% P3_T10_stream_annual.csv
\newcommand{\awcRampA}{3.8}% P3_T03_stream_by_month.csv
\newcommand{\awcRampB}{24.6}% P3_T03_stream_by_month.csv
\newcommand{\awcRampC}{42.5}% P3_T03_stream_by_month.csv
\newcommand{\awcLastMonth}{June 2016}% P3_T03_stream_by_month.csv
\newcommand{\awcNoCodeFirst}{July 2016}% P3_T03_stream_by_month.csv
\newcommand{\tagLowName}{\texttt{AWC-WEB:DAL}}% P3_T02_tag_table.csv
\newcommand{\tagLowShare}{6}% P3_T02_tag_table.csv
\newcommand{\tagHighName}{\texttt{ZHU}}% P3_T02_tag_table.csv
\newcommand{\tagHighShare}{94}% P3_T02_tag_table.csv
\newcommand{\zdvwcShare}{36}% P3_T02_tag_table.csv
\newcommand{\zdvShare}{85}% cells_tag.csv.gz
\newcommand{\zabfdcsFirst}{91}% cells_tag.csv.gz
\newcommand{\zabfdcsLow}{43}% cells_tag.csv.gz
\newcommand{\zabfdcsNfirst}{252}% cells_tag.csv.gz
\newcommand{\zabfdcsNlow}{3{,}409}% cells_tag.csv.gz
\newcommand{\stableTags}{\texttt{ZDV}, \texttt{ZLC}, \texttt{ZME} and \texttt{ZSE}}% P3_T16_stable_tags_annual.csv
\newcommand{\stableMin}{79}% P3_T16_stable_tags_annual.csv
\newcommand{\stableMax}{82}% P3_T16_stable_tags_annual.csv
\newcommand{\exAWCbreaks}{July 2002, May 2014, May 2016 and May 2020}% P3_T12_stream_breaks.csv
\newcommand{\untBreaks}{July 2014 and May 2020}% P3_T12_stream_breaks.csv
\newcommand{\artFDbreaks}{June 2016 and June 2022}% P3_T12_stream_breaks.csv
\newcommand{\artObreaks}{October 2008, April 2016, August 2018 and June 2024}% P3_T12_stream_breaks.csv
\newcommand{\stableFirstBreak}{September 2015}% P3_T12_stream_breaks.csv
\newcommand{\stOrTwoNone}{0.67}% P3_T13_source_adjusted_steps.csv
\newcommand{\stOrTwoStream}{1.00}% P3_T13_source_adjusted_steps.csv
\newcommand{\stOrTwoTag}{0.99}% P3_T13_source_adjusted_steps.csv
\newcommand{\stOrThreeNone}{1.24}% P3_T13_source_adjusted_steps.csv
\newcommand{\stOrThreeStream}{1.18}% P3_T13_source_adjusted_steps.csv
\newcommand{\stOrThreeTag}{1.03}% P3_T13_source_adjusted_steps.csv
\newcommand{\stOrSixNone}{0.68}% P3_T13_source_adjusted_steps.csv
\newcommand{\stOrSixStream}{0.63}% P3_T13_source_adjusted_steps.csv
\newcommand{\stOrSixTag}{0.64}% P3_T13_source_adjusted_steps.csv
\newcommand{\untWest}{3.4}% P3_T10b_stream_by_region.csv
\newcommand{\untCentral}{43.5}% P3_T10b_stream_by_region.csv
\newcommand{\untEast}{74.5}% P3_T10b_stream_by_region.csv
\newcommand{\untMidShare}{62}% P3_T18b_untagged_artcc_year.csv
\newcommand{\zidApr}{49}% P3_T18c_untagged_artcc_month.csv
\newcommand{\zidMay}{31}% P3_T18c_untagged_artcc_month.csv
\newcommand{\zidJun}{21}% P3_T18c_untagged_artcc_month.csv
\newcommand{\zidAug}{13}% P3_T18c_untagged_artcc_month.csv
\newcommand{\untBrkZau}{Jul 2015 and May 2020}% P3_T18_untagged_by_artcc.csv
\newcommand{\untBrkZid}{Jul 2007, Aug 2014 and May 2021}% P3_T18_untagged_by_artcc.csv
\newcommand{\untBrkZmp}{Dec 2008, Mar 2014, Nov 2015, Apr 2019, Apr 2020 and Jan 2024}% P3_T18_untagged_by_artcc.csv
\newcommand{\untBrkZbw}{Aug 2017, Sep 2021 and Dec 2023}% P3_T18_untagged_by_artcc.csv
\newcommand{\untBrkZdc}{Jul 2019}% P3_T18_untagged_by_artcc.csv
\newcommand{\untBrkZob}{Jun 2017 and May 2024}% P3_T18_untagged_by_artcc.csv
\newcommand{\untSpanZny}{September 2020}% P3_T18_untagged_by_artcc.csv
\newcommand{\zidNApr}{632}% P3_T18c_untagged_artcc_month.csv
\newcommand{\zidNJul}{3{,}252}% P3_T18c_untagged_artcc_month.csv
\newcommand{\untZidLate}{97}% P3_T18_untagged_by_artcc.csv
\newcommand{\untZbwLate}{99}% P3_T18_untagged_by_artcc.csv
\newcommand{\untZdcLate}{96}% P3_T18_untagged_by_artcc.csv
\newcommand{\untZnyLate}{95}% P3_T18_untagged_by_artcc.csv
\newcommand{\untZjxLate}{93}% P3_T18_untagged_by_artcc.csv
\newcommand{\untZjxMid}{11}% P3_T18_untagged_by_artcc.csv
\newcommand{\untZkcLate}{5}% P3_T18_untagged_by_artcc.csv
\newcommand{\decRoneRtwoChange}{$-$10.7}% P3_T11_decomposition.csv
\newcommand{\decRoneRtwoComp}{$-$12.2}% P3_T11_decomposition.csv
\newcommand{\decRfiveRsixChange}{$-$10.6}% P3_T11_decomposition.csv
\newcommand{\decRfiveRsixWithin}{$-$11.0}% P3_T11_decomposition.csv
\newcommand{\decRfiveRsixComp}{$+$0.3}% P3_T11_decomposition.csv
\newcommand{\decRoneRsixChange}{$-$26.7}% P3_T11_decomposition.csv
\newcommand{\decRoneRsixFrac}{30}% P3_T11_decomposition.csv
\newcommand{\decYearsFrac}{18}% P3_T11_decomposition.csv
\newcommand{\decRoneRtwoFrac}{114}% P3_T11_decomposition.csv
\newcommand{\decRoneRtwoFracMin}{98}% P3_T11_decomposition.csv
\newcommand{\decRoneRtwoFracMax}{114}% P3_T11_decomposition.csv
\newcommand{\decRoneRtwoFracPos}{98}% P3_T11_decomposition.csv
\newcommand{\decRoneRtwoFracThreeMin}{112}% P3_T11_decomposition.csv
\newcommand{\decRoneRtwoFracThreeMax}{112}% P3_T11_decomposition.csv
\newcommand{\decRoneRsixFracTag}{30}% P3_T11_decomposition.csv
\newcommand{\decYearsFracTag}{24}% P3_T11_decomposition.csv
\newcommand{\decRoneRsixFracCenter}{7}% P3_T11_decomposition.csv
\newcommand{\decYearsFracCenter}{$-$3}% P3_T11_decomposition.csv
\newcommand{\decRoneRsixFracPos}{13}% P3_T11_decomposition.csv
\newcommand{\decYearsFracPos}{4}% P3_T11_decomposition.csv
\newcommand{\decLateComp}{$+$3.3}% P3_T11_decomposition.csv
\newcommand{\decLateChange}{$-$17.0}% P3_T11_decomposition.csv
\newcommand{\decEndMin}{10}% P3_T11c_composition_end_years.csv
\newcommand{\decEndMax}{47}% P3_T11c_composition_end_years.csv
\newcommand{\decEndMinCenter}{$-$12}% P3_T11c_composition_end_years.csv
\newcommand{\decEndMaxCenter}{22}% P3_T11c_composition_end_years.csv
\newcommand{\ctrZkcA}{68}% P3_T11b_decomposition_by_source.csv
\newcommand{\ctrZkcB}{37}% P3_T11b_decomposition_by_source.csv
\newcommand{\ctrZtlA}{82}% P3_T11b_decomposition_by_source.csv
\newcommand{\ctrZtlB}{30}% P3_T11b_decomposition_by_source.csv
\newcommand{\ctrZdvA}{83}% P3_T11b_decomposition_by_source.csv
\newcommand{\ctrZdvB}{44}% P3_T11b_decomposition_by_source.csv
\newcommand{\shareLateReports}{76}% P2_T26_annual_shares.csv
\newcommand{\nTagLevels}{44}% P3_T11_decomposition.csv
\newcommand{\trPoolAA}{0.64}% P3_T14_within_stream_trends.csv
\newcommand{\trPoolAACI}{0.55--0.84}% P3_T14_within_stream_trends.csv
\newcommand{\trPoolDD}{1.09}% P3_T14_within_stream_trends.csv
\newcommand{\trStreamAA}{0.56}% P3_T14_within_stream_trends.csv
\newcommand{\trStreamAACI}{0.48--0.86}% P3_T14_within_stream_trends.csv
\newcommand{\trStreamDD}{0.99}% P3_T14_within_stream_trends.csv
\newcommand{\trTagAA}{0.52}% P3_T14_within_stream_trends.csv
\newcommand{\trTagAACI}{0.44--0.73}% P3_T14_within_stream_trends.csv
\newcommand{\trTagDD}{0.79}% P3_T14_within_stream_trends.csv
\newcommand{\trUNTspan}{0.45 (0.36--0.68)}% P3_T14_within_stream_trends.csv
\newcommand{\trUNTspanWin}{2001--2025}% P3_T14_within_stream_trends.csv
\newcommand{\trARTOspan}{0.65 (0.58--1.14)}% P3_T14_within_stream_trends.csv
\newcommand{\trARTOspanWin}{2001--2025}% P3_T14_within_stream_trends.csv
\newcommand{\trARTFDspan}{0.71 (0.25--1.13)}% P3_T14_within_stream_trends.csv
\newcommand{\trARTFDspanWin}{2011--2025}% P3_T14_within_stream_trends.csv
\newcommand{\trAWCAspan}{1.48 (1.17--2.35)}% P3_T14_within_stream_trends.csv
\newcommand{\trAWCAspanWin}{2003--2016}% P3_T14_within_stream_trends.csv
\newcommand{\trARTOlateCI}{0.03--6.91}% P3_T14_within_stream_trends.csv
\newcommand{\trStableEarly}{0.91}% P3_T14_within_stream_trends.csv
\newcommand{\trStableEarlyCI}{0.59--1.23}% P3_T14_within_stream_trends.csv
\newcommand{\trStableAll}{0.66}% P3_T14_within_stream_trends.csv
\newcommand{\trStableAllCI}{0.54--1.02}% P3_T14_within_stream_trends.csv
\newcommand{\trCenterAA}{0.49}% P3_T14_within_stream_trends.csv
\newcommand{\trCenterAACI}{0.43--0.68}% P3_T14_within_stream_trends.csv
\newcommand{\trCenterDD}{0.79}% P3_T14_within_stream_trends.csv
\newcommand{\nTagLevAA}{50}% P3_T14_within_stream_trends.csv
\newcommand{\nTagLevDD}{35}% P3_T14_within_stream_trends.csv
\newcommand{\nTagLevEE}{35}% P3_T14_within_stream_trends.csv
\newcommand{\commonPrimOR}{0.89}% P2_T23_sensitivity.csv
\newcommand{\commonPrimCI}{0.76--1.15}% P2_T23_sensitivity.csv
\newcommand{\frShareFirst}{56.3}% P3_T15_intensity_rule.csv
\newcommand{\frShareLast}{27.1}% P3_T15_intensity_rule.csv
\newcommand{\frGapFirst}{8.3}% P3_T15_intensity_rule.csv
\newcommand{\frGapLast}{10.7}% P3_T15_intensity_rule.csv
\newcommand{\frTrendAA}{0.57}% P3_T15b_intensity_rule_trends.csv
\newcommand{\frTrendAACI}{0.48--0.83}% P3_T15b_intensity_rule_trends.csv
\newcommand{\frBreaks}{November 2004, August 2016 and May 2020}% P3_T15b_intensity_rule_trends.csv
\newcommand{\srTrendAA}{0.58}% P3_T15b_intensity_rule_trends.csv
\newcommand{\srTrendAACI}{0.48--0.82}% P3_T15b_intensity_rule_trends.csv
\newcommand{\stratHitTwo}{9}% P2_T15_stratum_breaks.csv
\newcommand{\stratHitSix}{12}% P2_T15_stratum_breaks.csv
\newcommand{\nStrata}{14}% P2_T15_stratum_breaks.csv
\newcommand{\hetBandDev}{3.8}% P2_T24_step_by_stratum.csv
\newcommand{\hetRegionDev}{15.6}% P2_T24_step_by_stratum.csv
\newcommand{\hetClassDev}{5.5}% P2_T24_step_by_stratum.csv
\newcommand{\hetSeasonDev}{2.1}% P2_T24_step_by_stratum.csv
\newcommand{\sbWS}{December 2004, May 2009, May 2016 and June 2020}% P2_T12_breaks_all_series.csv
\newcommand{\sbNEG}{December 2004, April 2007, October 2008, April 2015 and June 2020}% P2_T12_breaks_all_series.csv
\newcommand{\sevOne}{2.37}% P2_T27_regime_shares.csv
\newcommand{\sevLast}{0.35}% P2_T27_regime_shares.csv
\newcommand{\thModLast}{0.68}% P2_T25_threshold_steps.csv
\newcommand{\thSevLast}{0.64}% P2_T25_threshold_steps.csv
\newcommand{\ordFullStepLast}{0.53}% P2_T31_ordinal_steps.csv
\newcommand{\ordFullStepLastCI}{0.49--0.58}% P2_T31_ordinal_steps.csv
\newcommand{\tagTabMin}{3{,}000}% P3_T02_tag_table.csv
\newcommand{\streamRatio}{2.4}% P3_T10_stream_annual.csv (pooled MOD+ share, highest/lowest stream)

%% file: abstract.tex
% Generated by analysis/18_paper_numbers.py from the same values as abstract-arxiv.txt.
Reanalyses and climate models indicate that clear-air turbulence at cruise altitudes is becoming more frequent. This paper asks which trend statements the public U.S.\ archive of pilot reports (PIREPs) supports. Its 15{,}964{,}131 records for January 2001 to October 2026, from the Iowa Environmental Mesonet, were hashed, decoded with a tested parser and de-duplicated. The primary sample is 1{,}922{,}573 turbulence-describing reports from transport jets at 25{,}000--45{,}000\,ft over the contiguous United States in 2001--2025. Their share of moderate-or-greater (MOD+) reports falls from 64.6\% in 2001 to 37.7\% in 2025; the odds ratio per decade is 0.64 (nominal 95\% interval 0.55--0.84). Tags in the text identify report-source streams: airline submissions through the Aviation Weather Center web form, tags of air route traffic control centers, and untagged reports. Their MOD+ shares differ up to 2.4-fold, and their mix changes. The mix accounts for 98--114\% of the fall in 2004--2005, however a source is defined. Over the whole period its share depends on that definition and on the years compared: 10--47\% between single years with streams as sources, $-$12\% to 22\% with the tag forms of each center pooled. The rest occurs within sources, including center-specific falls among untagged reports. Stream or tag fixed effects steepen the 2001--2025 odds ratio to 0.56 or 0.52, as most reports fall in 2015--2025, when the mix moved toward streams with higher MOD+ shares. A change-point detector calibrated for autocorrelated noise finds four or five breaks, and about four on a simulated smooth decline; a pre-specified shape test rejects the five-step model but not smooth change. Trend estimates from the archive therefore depend on the window, the denominator and the source mix. Reading them as atmospheric change requires source-aware models and calibration against an independent atmospheric record.

%% file: tables/tab_streams.tex
% source: analysis/out/p3/P3_T10_stream_annual.csv, P3_T02_tag_table.csv
\begin{tabular}{@{}lp{2.3cm}p{3.6cm}lrlrl@{}}
\toprule
Code & Stream & Tag forms (examples) & Years & TD reports & Peak share & MOD+ & Range \\
\midrule
AWC-A & AWC web form, airline code & \texttt{AWC-WEB:SWA} & 2003--2016 & 128{,}222 & 35\% (2007) & 29\% & 23--33\% \\
AWC-F & AWC web form, FAA facility & \texttt{AWC-WEB:KZFW}, \texttt{ZFW AWC-WEB} & 2004--2025 & 68{,}147 & 8\% (2016) & 64\% & 36--76\% \\
AWC-N & AWC web form, no code & \texttt{AWC-WEB:} & 2016--2025 & 61{,}938 & 13\% (2017) & 36\% & 28--47\% \\
ART-FD & ARTCC, FD suffix & \texttt{ZTLFD}, \texttt{ZKC FDC}, \texttt{ZAB/FDCS} & 2011--2025 & 318{,}473 & 25\% (2019) & 41\% & 37--60\% \\
ART-O & ARTCC, other tags & \texttt{ZDV}, \texttt{FM ZKC}, \texttt{ZOACWSU}, \texttt{ZDVWC-04} & 2001--2025 & 402{,}778 & 51\% (2003) & 69\% & 51--79\% \\
UNT & untagged & -- & 2001--2025 & 943{,}015 & 66\% (2021) & 41\% & 30--66\% \\
All & & & 2001--2025 & 1{,}922{,}573 & & 47\% & 37--67\% \\
\bottomrule
\end{tabular}

%% file: tables/tab_naive.tex
% source: analysis/out/p2/P2_T20_naive_trends.csv
\begin{tabular}{@{}lllll@{}}
\toprule
 & \multicolumn{2}{c}{Transport jets} & \multicolumn{2}{c}{All aircraft classes} \\
\cmidrule(lr){2-3}\cmidrule(lr){4-5}
Window & MOD+ / TD & W\&S ratio & MOD+ / TD & W\&S ratio \\
\midrule
2001--2025 & 0.64 (0.55--0.84) & 0.70 (0.57--1.10) & 0.71 (0.58--1.00) & 0.82 (0.63--1.39) \\
2003--2025 & 0.64 (0.51--0.80) & 0.70 (0.49--1.11) & 0.69 (0.52--0.91) & 0.79 (0.51--1.30) \\
2005--2025 & 0.64 (0.49--0.82) & 0.70 (0.45--1.16) & 0.67 (0.50--0.89) & 0.77 (0.47--1.36) \\
2010--2025 & 0.54 (0.44--0.60) & 0.52 (0.39--0.73) & 0.55 (0.45--0.61) & 0.54 (0.39--0.81) \\
2003--2019 & 0.76 (0.57--1.25) & 1.01 (0.75--1.78) & 0.87 (0.61--1.47) & 1.22 (0.87--2.11) \\
2005--2015 & 1.09 (0.81--1.84) & 1.53 (0.99--3.56) & 1.25 (0.89--2.06) & 1.82 (1.18--3.71) \\
2015--2025 & 0.55 (0.34--0.88) & 0.45 (0.22--0.86) & 0.54 (0.35--0.87) & 0.45 (0.22--0.84) \\
\bottomrule
\end{tabular}

%% file: tables/tab_sim.tex
% source: analysis/out/p3/P3_S1_null_calibration.csv, P3_S2_scenarios.csv, P3_S5_slope_bias.csv
\begin{tabular}{@{}p{8.2cm}rrrr@{}}
\toprule
Scenario and measure & $c=3$ & $c=6$ & $c=8$ & LRV \\
\midrule
Constant, $\rho=0$: share with $\ge$1 break & 0.2\% & 0.0\% & 0.0\% & 0.3\% \\
Constant, $\rho=0.5$: share with $\ge$1 break & 50.6\% & 4.6\% & 1.0\% & 3.0\% \\
Constant, $\rho=0.7$: share with $\ge$1 break & 94.4\% & 40.4\% & 17.0\% & 33.5\% \\
Constant, $\rho=0.5$: mean breaks & 1.26 & 0.07 & 0.01 & 0.05 \\
Linear decline, $\rho=0.5$: mean breaks & 5.7 & 4.1 & 3.6 & 4.0 \\
Linear decline, $\rho=0.5$: pooled within-segment OR & 0.92 & 0.84 & 0.81 & 0.83 \\
Spline, 8 df, $\rho=0.5$: mean breaks & 7.5 & 5.4 & 4.7 & 5.5 \\
Six steps, $\rho=0.5$: Nov 2006 step recovered & 52\% & 23\% & 13\% & 19\% \\
Six steps, $\rho=0.5$: May 2020 step recovered & 100\% & 100\% & 100\% & 100\% \\
\bottomrule
\end{tabular}

%% file: tables/tab_regimes.tex
% source: analysis/out/p2/P2_T11_regimes_frozen.csv, P2_T21_regime_steps.csv
\begin{tabular}{@{}llrrlcl@{}}
\toprule
Segment & Months & $n$ (TD) & Adj.\ MOD+ & Step OR (95\% CI) & Det.\ freq. & 5--95\% date \\
\midrule
R1 & 2001-01--2004-10 & 49{,}119 & 63.3\% & -- & -- & -- \\
R2 & 2004-11--2009-04 & 165{,}743 & 53.0\% & 0.67 (0.61--0.73) & 99\% & 2004-08--2005-01 \\
R3 & 2009-05--2014-06 & 216{,}303 & 58.3\% & 1.24 (1.14--1.33) & 84\% & 2008-10--2010-01 \\
R4 & 2014-07--2016-04 & 123{,}026 & 53.5\% & 0.84 (0.80--0.89) & 47\% & 2014-03--2016-05 \\
R5 & 2016-05--2020-04 & 449{,}172 & 48.5\% & 0.83 (0.78--0.87) & 58\% & 2014-07--2016-09 \\
R6 & 2020-05--2025-12 & 919{,}190 & 39.3\% & 0.68 (0.64--0.73) & 100\% & 2020-04--2020-06 \\
\bottomrule
\end{tabular}

%% file: tables/tab_decomp.tex
% source: analysis/out/p3/P3_T11_decomposition.csv
\begin{tabular}{@{}lrrrrrrrr@{}}
\toprule
 & & & & \multicolumn{2}{c}{Streams} & Tags & Centers & Centers, untagged \\
 & & & & & & & & by position \\
\cmidrule(lr){5-6}\cmidrule(lr){7-7}\cmidrule(lr){8-8}\cmidrule(lr){9-9}
Periods & MOD+ A & MOD+ B & Change & Comp. & Within & Comp. & Comp. & Comp. \\
\midrule
R1 $\to$ R2 & 65.7 & 55.0 & $-$10.7 & $-$12.2 (114\%) & +1.5 & $-$12.0 (112\%) & $-$11.9 (112\%) & $-$10.5 (98\%) \\
R2 $\to$ R3 & 55.0 & 59.6 & +4.6 & +2.0 (44\%) & +2.6 & +4.3 (94\%) & +4.3 (94\%) & +4.8 (104\%) \\
R3 $\to$ R4 & 59.6 & 55.0 & $-$4.6 & +0.5 ($-$11\%) & $-$5.1 & +1.3 ($-$29\%) & +1.5 ($-$33\%) & +0.6 ($-$12\%) \\
R4 $\to$ R5 & 55.0 & 49.6 & $-$5.4 & +1.9 ($-$36\%) & $-$7.3 & +3.6 ($-$67\%) & +3.8 ($-$70\%) & +4.5 ($-$83\%) \\
R5 $\to$ R6 & 49.6 & 39.0 & $-$10.6 & +0.3 ($-$3\%) & $-$11.0 & $-$1.0 (9\%) & +0.4 ($-$4\%) & $-$0.4 (4\%) \\
R1 $\to$ R6 & 65.7 & 39.0 & $-$26.7 & $-$7.9 (30\%) & $-$18.7 & $-$8.0 (30\%) & $-$1.8 (7\%) & $-$3.4 (13\%) \\
2001 $\to$ 2025 & 64.6 & 37.7 & $-$26.8 & $-$4.7 (18\%) & $-$22.1 & $-$6.6 (24\%) & +0.7 ($-$3\%) & $-$1.1 (4\%) \\
2005 $\to$ 2015 & 55.6 & 54.7 & $-$0.9 & +2.6 ($-$281\%) & $-$3.5 & +5.9 ($-$632\%) & +6.4 ($-$686\%) & +6.2 ($-$671\%) \\
2015 $\to$ 2025 & 54.7 & 37.7 & $-$17.0 & +3.3 ($-$19\%) & $-$20.2 & +1.0 ($-$6\%) & +4.8 ($-$28\%) & +5.3 ($-$31\%) \\
\bottomrule
\end{tabular}

%% file: tables/tab_artcc.tex
% source: analysis/out/p3/P3_T18_untagged_by_artcc.csv
\begin{tabular}{@{}lrrrrrrrrp{4.6cm}@{}}
\toprule
 & & \multicolumn{4}{c}{Untagged share (\%)} & \multicolumn{3}{c}{MOD+ of untagged (\%)} & \\
\cmidrule(lr){3-6}\cmidrule(lr){7-9}
Center & TD reports & 2001--04 & 2010--14 & 2015--19 & 2020--25 & 2013 & 2019 & 2021 & Breaks of the untagged index (segment levels, \%) \\
\midrule
ZBW & 65{,}410 & 85 & 88 & 96 & 99 & 63 & 49 & 44 & 2017-08; 2021-09; 2023-12 (59, 48, 41, 33) \\
ZMP & 229{,}429 & 85 & 92 & 95 & 98 & 55 & 40 & 25 & 2008-12; 2014-03; 2015-11; 2019-04; 2020-04; 2024-01 (66, 52, 40, 54, 38, 25, 31) \\
ZAU & 165{,}847 & 83 & 89 & 94 & 98 & 61 & 39 & 31 & 2015-07; 2020-05 (61, 38, 28) \\
ZID & 211{,}297 & 58 & 86 & 92 & 97 & 54 & 47 & 25 & 2007-07; 2014-08; 2021-05 (63, 53, 43, 25) \\
ZDC & 67{,}992 & 81 & 74 & 83 & 96 & 68 & 61 & 57 & 2019-07 (64, 57) \\
ZNY & 22{,}312 & 49 & 84 & 87 & 95 & 68 & 69 & 67 & 2023-02 (66, 49) \\
ZJX & 94{,}409 & 54 & 11 & 70 & 93 & 51 & 41 & 41 & 2019-02; 2022-05 (52, 41, 28) \\
ZMA & 39{,}868 & 67 & 40 & 66 & 71 & 74 & 42 & 36 & -- \\
ZOB & 73{,}142 & 91 & 87 & 83 & 66 & 80 & 68 & 63 & 2017-06; 2024-05 (76, 63, 48) \\
ZOA & 49{,}535 & 36 & 5 & 4 & 13 & 44 & 53 & 43 & -- \\
ZTL & 106{,}545 & 52 & 17 & 8 & 7 & 50 & 51 & 29 & none (37) \\
ZHU & 45{,}085 & 85 & 3 & 8 & 6 & -- & 76 & 80 & -- \\
ZLA & 34{,}685 & 21 & 5 & 6 & 6 & -- & 63 & -- & -- \\
ZKC & 159{,}870 & 12 & 10 & 4 & 5 & 53 & 44 & 26 & -- \\
ZME & 76{,}762 & 33 & 7 & 9 & 4 & -- & 67 & 22 & -- \\
ZDV & 129{,}273 & 10 & 8 & 6 & 4 & 78 & 62 & 54 & -- \\
ZLC & 87{,}196 & 9 & 3 & 2 & 3 & -- & 46 & -- & -- \\
ZSE & 59{,}086 & 61 & 2 & 1 & 3 & -- & -- & -- & -- \\
ZAB & 105{,}854 & 39 & 16 & 4 & 2 & 75 & 60 & -- & -- \\
ZFW & 71{,}897 & 52 & 4 & 18 & 1 & -- & -- & -- & -- \\
\bottomrule
\end{tabular}

%% file: tables/tab_streambreaks.tex
% source: analysis/out/p3/P3_T12_stream_breaks.csv, P3_T17_stream_index.csv
\begin{tabular}{@{}p{2.9cm}p{1.5cm}rp{2.8cm}rp{3.0cm}p{1.9cm}@{}}
\toprule
Series & Months & $n$ (TD) & Breaks, $\beta=6\log T$ & $\hat\rho$ & Breaks, $\beta=3\log T$ & Levels (\%) \\
\midrule
Pooled (primary) & 2001-01--2025-12 & 1{,}922{,}553 & 2004-11, 2009-05, 2014-07, 2016-05, 2020-05 & 0.50 & 2004-11, 2006-11, 2009-05, 2014-07, 2016-05, 2020-05 & 63; 53; 58; 54; 49; 39 \\
Pooled, stream-adjusted & 2001-01--2025-12 & 1{,}922{,}553 & 2009-05, 2014-07, 2016-05, 2020-05, 2024-06 & 0.43 & 2009-05, 2014-07, 2016-06, 2020-05, 2024-06 & 58; 62; 56; 49; 41; 34 \\
Pooled, tag-adjusted & 2001-01--2025-12 & 1{,}922{,}553 & 2014-07, 2016-08, 2020-05, 2024-06 & 0.43 & 2014-07, 2016-08, 2020-05, 2024-06 & 62; 55; 48; 40; 35 \\
Pooled, AWC streams removed & 2001-01--2025-12 & 1{,}664{,}246 & 2002-07, 2014-05, 2016-05, 2020-05 & 0.45 & 2002-07, 2014-05, 2016-05, 2020-05 & 61; 66; 58; 50; 39 \\
Stream AWC-A & 2003-10--2016-06 & 128{,}099 & 2008-09 & 0.42 & 2005-09, 2006-10, 2008-09 & 23; 31 \\
Stream AWC-F & 2016-08--2024-06 & 35{,}925 & 2019-06 & 0.42 & 2018-02, 2019-03, 2021-07 & 69; 54 \\
Stream AWC-N & 2016-07--2024-06 & 56{,}573 & 2018-06 & 0.24 & 2018-06 & 32; 37 \\
Stream ART-FD & 2011-08--2025-12 & 318{,}047 & 2016-06, 2022-06 & 0.32 & 2016-06, 2022-06 & 54; 42; 37 \\
Stream ART-O & 2001-10--2025-12 & 399{,}220 & 2008-10, 2016-04, 2018-08, 2024-06 & 0.37 & 2008-10, 2016-04, 2018-10, 2024-06 & 73; 78; 64; 76; 51 \\
Stream UNT & 2001-10--2025-12 & 938{,}560 & 2014-07, 2020-05 & 0.48 & 2014-07, 2019-05, 2020-05 & 60; 49; 32 \\
Plain tags ZDV, ZLC, ZME, ZSE, tag-adjusted & 2001-10--2025-12 & 221{,}068 & 2015-09, 2017-01, 2021-12, 2024-01 & 0.30 & 2006-12, 2015-09, 2017-01, 2021-12, 2024-01 & 81; 72; 80; 73; 64 \\
\bottomrule
\end{tabular}

%% file: tables/tab_trends.tex
% source: analysis/out/p3/P3_T14_within_stream_trends.csv
\begin{tabular}{@{}p{6.6cm}lrl@{}}
\toprule
Model & Window & $n$ (TD) & OR per decade (95\% CI) \\
\midrule
All streams, no source terms & 2001--2025 & 1{,}922{,}573 & 0.64 (0.55--0.84) \\
All streams, no source terms & 2005--2015 & 466{,}972 & 1.09 (0.81--1.84) \\
All streams, no source terms & 2015--2025 & 1{,}466{,}872 & 0.55 (0.34--0.88) \\
All streams, stream fixed effects & 2001--2025 & 1{,}922{,}573 & 0.56 (0.48--0.86) \\
All streams, stream fixed effects & 2005--2015 & 466{,}972 & 0.99 (0.78--1.49) \\
All streams, stream fixed effects & 2015--2025 & 1{,}466{,}872 & 0.44 (0.33--0.80) \\
All streams, tag fixed effects & 2001--2025 & 1{,}922{,}573 & 0.52 (0.44--0.73) \\
All streams, tag fixed effects & 2005--2015 & 466{,}972 & 0.79 (0.68--1.10) \\
All streams, tag fixed effects & 2015--2025 & 1{,}466{,}872 & 0.44 (0.33--0.71) \\
All streams, center fixed effects (untagged by position) & 2001--2025 & 1{,}922{,}573 & 0.49 (0.43--0.68) \\
All streams, center fixed effects (untagged by position) & 2005--2015 & 466{,}972 & 0.79 (0.70--1.04) \\
All streams, center fixed effects (untagged by position) & 2015--2025 & 1{,}466{,}872 & 0.42 (0.27--0.90) \\
Within stream AWC-A & 2003--2016 & 128{,}222 & 1.48 (1.17--2.35) \\
Within stream AWC-A & 2005--2015 & 117{,}409 & 1.50 (1.04--2.93) \\
Within stream AWC-F & 2007--2025 & 67{,}930 & 0.55 (0.40--0.83) \\
Within stream AWC-F & 2015--2025 & 47{,}848 & 0.45 (0.17--0.94) \\
Within stream AWC-N & 2016--2025 & 61{,}929 & 1.25 (0.37--3.49) \\
Within stream ART-FD & 2011--2025 & 318{,}472 & 0.71 (0.25--1.13) \\
Within stream ART-FD & 2015--2025 & 313{,}245 & 0.75 (0.51--1.88) \\
Within stream ART-O & 2001--2025 & 402{,}778 & 0.65 (0.58--1.14) \\
Within stream ART-O & 2005--2015 & 144{,}006 & 1.28 (1.12--1.72) \\
Within stream ART-O & 2015--2025 & 247{,}631 & 0.37 (0.03--6.91) \\
Within stream UNT & 2001--2025 & 943{,}015 & 0.45 (0.36--0.68) \\
Within stream UNT & 2005--2015 & 172{,}636 & 0.61 (0.50--1.10) \\
Within stream UNT & 2015--2025 & 776{,}406 & 0.35 (0.14--0.69) \\
Plain ARTCC tags ZDV, ZLC, ZME, ZSE, tag fixed effects & 2003--2019 & 137{,}213 & 0.91 (0.59--1.23) \\
Plain ARTCC tags ZDV, ZLC, ZME, ZSE, tag fixed effects & 2001--2025 & 222{,}996 & 0.66 (0.54--1.02) \\
\bottomrule
\end{tabular}

%% file: tables/tab_tags.tex
% source: analysis/out/p3/P3_T02_tag_table.csv
\begin{tabular}{@{}llllrl@{}}
\toprule
Tag & Stream & Years & TD reports & MOD+ & Example \\
\midrule
\texttt{ZTL/FD} & ART-FD & 2015--2025 & 97{,}285 & 32\% & \texttt{/RM ZTLFD-39} \\
\texttt{ZKC/FDC} & ART-FD & 2011--2025 & 88{,}163 & 38\% & \texttt{/RM ZKC FDC} \\
\texttt{AWC-WEB:SWA} & AWC-A & 2004--2016 & 76{,}580 & 38\% & \texttt{/RM AWC-WEB:SWA} \\
\texttt{ZAB/FDCS} & ART-FD & 2015--2025 & 74{,}258 & 54\% & \texttt{/RM ZAB/FDCS} \\
\texttt{ZLC} & ART-O & 2001--2025 & 71{,}101 & 78\% & \texttt{/RM ZLC} \\
\texttt{AWC-WEB:<none>} & AWC-N & 2004--2025 & 61{,}938 & 36\% & \texttt{/RM AWC-WEB:} \\
\texttt{ZME} & ART-O & 2001--2025 & 55{,}896 & 79\% & \texttt{/RM ZME} \\
\texttt{ZDV} & ART-O & 2001--2025 & 51{,}206 & 83\% & \texttt{/RM ZDV} \\
\texttt{ZSE} & ART-O & 2001--2025 & 44{,}793 & 66\% & \texttt{/RM ..ZSE} \\
\texttt{AWC-WEB:ASA} & AWC-A & 2003--2016 & 33{,}666 & 15\% & \texttt{...EA...FROM TOC-PPOSN AWC-WEB:ASA} \\
\texttt{ZDV/WC} & ART-O & 2024--2025 & 32{,}862 & 36\% & \texttt{/RM ZDVWC-} \\
\texttt{ZKC/FD} & ART-FD & 2011--2025 & 30{,}464 & 38\% & \texttt{/RM ZKC FD} \\
\texttt{ZKC} & ART-O & 2001--2025 & 25{,}248 & 58\% & \texttt{/RM FMZKC} \\
\texttt{ZFW} & ART-O & 2001--2025 & 19{,}961 & 42\% & \texttt{/RM -ZFW50} \\
\texttt{ZOA/CWSU} & ART-O & 2004--2025 & 18{,}428 & 55\% & \texttt{/RM ZOA CWSU} \\
\texttt{AWC-WEB:<ZFW>} & AWC-F & 2017--2025 & 17{,}774 & 45\% & \texttt{/RM ZFW AWC-WEB} \\
\texttt{ZHU} & ART-O & 2003--2025 & 15{,}918 & 94\% & \texttt{/RM ZHU} \\
\texttt{ZDV/FD} & ART-FD & 2014--2024 & 14{,}332 & 73\% & \texttt{/RM ZDVFD} \\
\texttt{ZOB} & ART-O & 2001--2025 & 13{,}322 & 62\% & \texttt{/RM ZOB} \\
\texttt{ZMA/FD} & ART-FD & 2021--2024 & 11{,}591 & 22\% & \texttt{/RM ZMAFD} \\
\texttt{AWC-WEB:KZFW} & AWC-F & 2003--2016 & 11{,}286 & 63\% & \texttt{/RM AWC-WEB:KZFW} \\
\texttt{ZAB} & ART-O & 2001--2025 & 10{,}636 & 70\% & \texttt{/RM ZAB} \\
\texttt{AWC-WEB:<ZHU>} & AWC-F & 2016--2023 & 10{,}036 & 88\% & \texttt{/RM FM ZHU AWC-WEB} \\
\texttt{AWC-WEB:DAL} & AWC-A & 2005--2014 & 9{,}695 & 6\% & \texttt{/RM AWC-WEB:DAL} \\
\texttt{AWC-WEB:KZHU} & AWC-F & 2003--2016 & 8{,}819 & 78\% & \texttt{/RM AWC-WEB:KZHU} \\
\texttt{AWC-WEB:<ZOA>} & AWC-F & 2015--2024 & 6{,}101 & 55\% & \texttt{/RM ZOA CWSU AWC-WEB} \\
\texttt{ZLA/CWSU} & ART-O & 2001--2025 & 5{,}495 & 67\% & \texttt{/RM ZLA CWSU} \\
\texttt{ZJX/CWSU} & ART-O & 2003--2018 & 5{,}406 & 83\% & \texttt{/RM ZJX CWSU} \\
\texttt{AWC-WEB:COA} & AWC-A & 2003--2016 & 4{,}943 & 26\% & \texttt{...GT CHOP ROUGH LOWER AWC-WEB:COA} \\
\texttt{AWC-WEB:<ZLA>} & AWC-F & 2016--2025 & 4{,}367 & 61\% & \texttt{/RM DURD 310-270 ZLAWC AWC-WEB:} \\
\texttt{ZMA/CWSU} & ART-O & 2002--2019 & 4{,}005 & 68\% & \texttt{/RM ZMA CWSU.} \\
\texttt{ZTL/CWSU} & ART-O & 2001--2019 & 3{,}699 & 84\% & \texttt{/RM CWSU ZTL} \\
\texttt{AWC-WEB:KZOA} & AWC-F & 2007--2016 & 3{,}550 & 59\% & \texttt{/RM ZOA CWSU AWC-WEB:KZOA} \\
\texttt{ZDV/CWSU} & ART-O & 2001--2014 & 3{,}125 & 89\% & \texttt{/RM CWSU ZDV} \\
\bottomrule
\end{tabular}

%% file: tables/tab_breaksens.tex
% source: analysis/out/p2/P2_T13_break_sensitivity.csv, P2_T12_breaks_all_series.csv
\begin{tabular}{@{}p{7.0cm}p{7.4cm}r@{}}
\toprule
Setting or series & Breaks (first month of new segment) & $\hat\rho$ \\
\midrule
\multicolumn{3}{@{}l}{\emph{Primary series, alternative settings}} \\
primary: calibrated penalty $6\log T$, minimum 12 months & 2004-11, 2009-05, 2014-07, 2016-05, 2020-05 & 0.50 \\
earlier draft's penalty $3\log T$ & 2004-11, 2006-11, 2009-05, 2014-07, 2016-05, 2020-05 & 0.47 \\
penalty $2\log T$ & 2004-11, 2006-11, 2009-05, 2014-07, 2016-05, 2020-05, 2024-06 & 0.45 \\
penalty $4\log T$ & 2004-11, 2009-05, 2014-07, 2016-05, 2020-05 & 0.50 \\
penalty $5\log T$ & 2004-11, 2009-05, 2014-07, 2016-05, 2020-05 & 0.50 \\
penalty $7\log T$ & 2004-11, 2009-05, 2015-09, 2020-05 & 0.55 \\
penalty $10\log T$ & 2004-11, 2016-04, 2020-05 & 0.62 \\
penalty $12\log T$ & 2004-11, 2016-04, 2020-05 & 0.62 \\
penalty calibrated at $\rho=0.6$ ($8\log T$) & 2004-11, 2009-05, 2015-09, 2020-05 & 0.55 \\
minimum length 6 & 2004-11, 2009-05, 2014-07, 2016-05, 2020-05 & 0.50 \\
minimum length 24 & 2004-11, 2009-05, 2016-04, 2020-05 & 0.55 \\
earlier draft's long-run-variance variant: $3\log T$ $\times$ $(1+\hat\rho)/(1-\hat\rho)$ & 2004-11, 2009-05, 2016-04, 2020-05 & 0.55 \\
binary segmentation & 2004-11, 2009-05, 2014-07, 2016-04, 2020-04 & 0.51 \\
piecewise-linear cost, calibrated ($8\log T$) & 2004-11, 2013-11 & 0.59 \\
series from 2003-01 & 2004-11, 2009-05, 2015-09, 2020-05 & 0.55 \\
series from 2005-01 & 2009-05, 2015-09, 2020-05 & 0.57 \\
\midrule
\multicolumn{3}{@{}l}{\emph{Other series}} \\
MOD+ / all reports (W\&S ratio), $\beta=6\log T$ & 2004-12, 2009-05, 2016-05, 2020-06 & 0.60 \\
MOD+ / all reports (W\&S ratio), $\beta=3\log T$ & 2004-11, 2007-04, 2008-05, 2009-05, 2016-05, 2020-05, 2022-01 & 0.51 \\
MOD+ / all reports (W\&S ratio), $\beta=8\log T$ (residual $\rho>0.55$) & 2004-12, 2009-04, 2020-05 & 0.64 \\
NEG share, $\beta=6\log T$ & 2004-12, 2007-04, 2008-10, 2015-04, 2020-06 & 0.55 \\
NEG share, $\beta=3\log T$ & 2004-12, 2007-04, 2008-10, 2011-08, 2015-04, 2020-06, 2021-12 & 0.47 \\
NEG share, $\beta=8\log T$ (residual $\rho>0.55$) & 2004-12, 2007-04, 2008-10, 2015-04, 2020-06 & 0.55 \\
SEV+ / TD, $\beta=6\log T$ & 2004-09, 2009-11, 2016-11, 2020-04 & 0.19 \\
SEV+ / TD, $\beta=3\log T$ & 2004-09, 2008-09, 2015-01, 2016-11, 2020-04 & 0.13 \\
LGT-MOD+ / TD, $\beta=6\log T$ & 2004-10, 2009-05, 2016-08, 2020-05 & 0.55 \\
LGT-MOD+ / TD, $\beta=3\log T$ & 2004-10, 2006-10, 2009-05, 2016-08, 2020-05 & 0.52 \\
MOD+ / TD, all aircraft classes, $\beta=6\log T$ & 2009-05, 2016-04, 2020-05 & 0.52 \\
MOD+ / TD, all aircraft classes, $\beta=3\log T$ & 2009-05, 2014-07, 2016-05, 2020-05, 2024-06 & 0.45 \\
log monthly TD reports (level shifts, calibrated) & 2003-09, 2006-09, 2015-07, 2022-05 & 0.59 \\
log monthly TD reports (piecewise linear, calibrated) & 2010-02, 2020-04 & 0.53 \\
\bottomrule
\end{tabular}

%% file: tables/tab_shape.tex
% source: analysis/out/p3/P3_S3_shape_comparison.csv
\begin{tabular}{@{}p{8.4cm}rrrr@{}}
\toprule
Shape & $k$ & $\hat\rho$ & BIC & $\Delta$BIC \\
\midrule
steps, calibrated detector (5: 2004-11, 2009-05, 2014-07, 2016-05, 2020-05) & 24 & 0.50 & -315.9 & 0.0 \\
linear & 15 & 0.80 & -312.5 & 3.4 \\
steps, earlier draft's breaks (6) & 26 & 0.47 & -312.4 & 3.4 \\
piecewise-linear, calibrated (2: 2004-11, 2013-11) & 21 & 0.61 & -310.6 & 5.3 \\
constant & 14 & 0.99 & -310.5 & 5.4 \\
natural spline df $=$ 8 & 22 & 0.61 & -308.7 & 7.1 \\
natural spline df $=$ 4 & 18 & 0.75 & -306.1 & 9.7 \\
natural spline df $=$ 12 & 26 & 0.53 & -300.6 & 15.3 \\
natural spline df $=$ 16 & 30 & 0.48 & -287.0 & 28.9 \\
continuous hinges at calibrated breaks (no jumps) & 25 & 0.67 & -278.1 & 37.8 \\
natural spline df $=$ 20 & 34 & 0.43 & -274.7 & 41.2 \\
natural spline df $=$ 24 & 38 & 0.38 & -263.8 & 52.1 \\
\bottomrule
\end{tabular}

%% file: tables/tab_srcsteps.tex
% source: analysis/out/p3/P3_T13_source_adjusted_steps.csv
\begin{tabular}{@{}llll@{}}
\toprule
Step & No source terms & Stream fixed effects; remaining & Tag fixed effects; remaining \\
\midrule
R1 $\to$ R2 (2004-11) & 0.67 (0.61--0.73) & 1.00 (0.94--1.06); 0\% & 0.99 (0.92--1.06); 3\% \\
R2 $\to$ R3 (2009-05) & 1.24 (1.14--1.33) & 1.18 (1.11--1.26); 78\% & 1.03 (0.97--1.09); 14\% \\
R3 $\to$ R4 (2014-07) & 0.84 (0.80--0.89) & 0.79 (0.75--0.84); 135\% & 0.76 (0.72--0.81); 154\% \\
R4 $\to$ R5 (2016-05) & 0.83 (0.78--0.87) & 0.75 (0.69--0.81); 153\% & 0.73 (0.69--0.77); 166\% \\
R5 $\to$ R6 (2020-05) & 0.68 (0.64--0.73) & 0.63 (0.57--0.71); 119\% & 0.64 (0.60--0.69); 115\% \\
\bottomrule
\end{tabular}

%% file: tables/tab_blocks.tex
% source: analysis/out/p2/P2_T19_bootstrap_blocks.csv
\begin{tabular}{@{}lrrrr@{}}
\toprule
Segment & Months & Block & Blocks per resample & Distinct resamples (at most) \\
\midrule
R1 & 46 & 11 & 5 & 205{,}962{,}976 \\
R2 & 54 & 13 & 5 & 459{,}165{,}024 \\
R3 & 62 & 15 & 5 & 916{,}132{,}832 \\
R4 & 22 & 6 & 4 & 234{,}256 \\
R5 & 48 & 12 & 4 & 5{,}308{,}416 \\
R6 & 68 & 17 & 4 & 21{,}381{,}376 \\
\bottomrule
\end{tabular}

%% file: tables/tab_coverage.tex
% source: analysis/out/p3/P3_S4_interval_coverage.csv, P3_S6_step_interval_coverage.csv, P3_S7_trend_coverage_by_window.csv
\begin{tabular}{@{}p{6.2cm}llll@{}}
\toprule
\multicolumn{5}{@{}l}{Coverage of nominal 95\% intervals (\%)} \\
\midrule
\multicolumn{5}{@{}l}{\emph{Trend slope, moving blocks across the window}} \\
Window (months) & $\rho=0.5$, 36 & $\rho=0.7$, 36 & $\rho=0.5$, 12 & $\rho=0.7$, 12 \\
2001--2025 (298), simulation plan & 90 & 91 & 90 & 87 \\
2001--2025 (298), repeat & 94 & 91 & 91 & 90 \\
2003--2025 (276) & 92 & 91 & 92 & 87 \\
2005--2025 (252) & 93 & 92 & 90 & 87 \\
2007--2025 (228) & 92 & 93 & 90 & 88 \\
2003--2019 (204) & 93 & 91 & 89 & 87 \\
2010--2025 (192) & 95 & 90 & 93 & 86 \\
2011--2025 (180) & 94 & 92 & 91 & 87 \\
2003--2016 (168) & 97 & 93 & 92 & 85 \\
2005--2015 (132) & 96 & 95 & 89 & 86 \\
2015--2025 (132) & 97 & 98 & 88 & 87 \\
2016--2025 (120) & 97 & 97 & 89 & 91 \\
\midrule
\multicolumn{5}{@{}l}{\emph{Steps at the calibrated breaks, blocks inside each segment}} \\
Scheme & $\rho=0.5$ & $\rho=0.7$ & Misses own & \\
& mean (range) & mean (range) & estimate, $\rho=0.5$ & \\
two moving blocks of half the segment (previous draft) & 67 (57--85) & 59 (50--76) & 4.7 & \\
circular, a quarter of the segment (used) & 87 (82--95) & 81 (71--92) & 0.0 & \\
circular, half the segment & 79 (72--91) & 73 (65--88) & 0.0 & \\
circular, 12 months & 86 (77--94) & 80 (68--93) & 0.0 & \\
stationary, mean 12 months & 83 (74--93) & 76 (64--90) & 0.0 & \\
\bottomrule
\end{tabular}

%% file: tables/tab_endyears.tex
% source: analysis/out/p3/P3_T11c_composition_end_years.csv
\begin{tabular}{@{}lrrrrr@{}}
\toprule
Start year & 2021 & 2022 & 2023 & 2024 & 2025 \\
\midrule
2001 & 46 (19) & 47 (21) & 46 (8) & 32 (0) & 18 (-3) \\
2002 & 46 (16) & 47 (22) & 47 (6) & 32 (-3) & 19 (-6) \\
2003 & 43 (17) & 45 (20) & 44 (7) & 30 (-1) & 17 (-4) \\
2004 & 38 (12) & 41 (14) & 40 (-1) & 24 (-11) & 10 (-12) \\
\bottomrule
\end{tabular}

%% file: tables/tab_sensitivity.tex
% source: analysis/out/p2/P2_T23_sensitivity.csv, P2_T21b_regime_steps_all_variants.csv
\begin{tabular}{@{}p{6.3cm}rll@{}}
\toprule
Variant & $n$ (denominator) & Pooled within-segment OR / decade & Last step OR \\
\midrule
primary & 1{,}922{,}573 & 0.89 (0.76--1.15) & 0.68 (0.64--0.73) \\
window 2003-2025 & 1{,}900{,}842 & 0.89 (0.76--1.16) & 0.68 (0.63--0.73) \\
window 2005-2025 & 1{,}868{,}470 & 0.89 (0.76--1.18) & 0.68 (0.63--0.73) \\
denominator: all /TB reports incl. NEG (W\&S ratio) & 2{,}375{,}336 & 0.88 (0.69--1.26) & 0.57 (0.53--0.63) \\
outcome: NEG share of /TB reports & 2{,}375{,}336 & 1.16 (0.72--1.60) & 2.35 (2.10--2.55) \\
outcome: SEV+ among TD & 1{,}922{,}573 & 0.70 (0.57--0.90) & 0.64 (0.57--0.72) \\
threshold: LGT-MOD counted as MOD+ & 1{,}922{,}573 & 0.81 (0.67--1.06) & 0.58 (0.54--0.62) \\
region: West only & 366{,}228 & 0.59 (0.41--1.05) & 0.82 (0.68--1.08) \\
region: Central and East & 1{,}556{,}345 & 0.96 (0.81--1.25) & 0.66 (0.62--0.71) \\
duplicates kept (all IEM records) & 2{,}162{,}315 & 0.93 (0.77--1.23) & 0.71 (0.66--0.77) \\
routine reports only (UUA removed) & 1{,}899{,}226 & 0.90 (0.76--1.16) & 0.68 (0.64--0.73) \\
context-flagged removed (convective/mountain-wave/IMC words) & 1{,}899{,}384 & 0.90 (0.76--1.16) & 0.68 (0.64--0.73) \\
all aircraft classes & 2{,}186{,}792 & 0.93 (0.78--1.25) & 0.68 (0.64--0.73) \\
class = MTOW bin instead of CWT class & 1{,}922{,}573 & 0.88 (0.75--1.14) & 0.67 (0.63--0.72) \\
segments: earlier draft's penalty 3 log T (2004-11, 2006-11, 2009-05, 2014-07, 2016-05, 2020-05) & 1{,}922{,}573 & 0.92 (0.78--1.29) & 0.68 (0.64--0.73) \\
segments: earlier draft's long-run-variance penalty (2004-11, 2009-05, 2016-04, 2020-05) & 1{,}922{,}573 & 0.82 (0.72--1.02) & 0.68 (0.63--0.73) \\
segments: penalty calibrated at $\rho=0.6$ (2004-11, 2009-05, 2015-09, 2020-05) & 1{,}922{,}573 & 0.82 (0.71--1.01) & 0.67 (0.62--0.72) \\
\bottomrule
\end{tabular}

%% file: tables/tab_annual.tex
% source: analysis/out/p2/P2_T26_annual_shares.csv
\begin{tabular}{@{}rrrrrrr@{}}
\toprule
Year & Reports with intensity & TD reports & MOD+ / TD & W\&S ratio & NEG share & SEV+ / TD \\
\midrule
2001 & 12{,}235 & 9{,}833 & 64.6 & 51.9 & 19.6 & 2.37 \\
2002 & 14{,}056 & 11{,}898 & 66.7 & 56.5 & 15.4 & 2.48 \\
2003 & 15{,}987 & 13{,}483 & 67.0 & 56.5 & 15.7 & 2.68 \\
2004 & 23{,}715 & 18{,}889 & 63.1 & 50.3 & 20.3 & 1.84 \\
2005 & 39{,}063 & 28{,}431 & 55.6 & 40.5 & 27.2 & 1.57 \\
2006 & 44{,}483 & 33{,}649 & 57.2 & 43.3 & 24.4 & 1.47 \\
2007 & 60{,}308 & 41{,}007 & 53.0 & 36.0 & 32.0 & 1.30 \\
2008 & 56{,}806 & 40{,}254 & 53.6 & 38.0 & 29.1 & 1.29 \\
2009 & 53{,}980 & 43{,}541 & 57.9 & 46.7 & 19.3 & 1.17 \\
2010 & 44{,}576 & 35{,}870 & 59.8 & 48.1 & 19.5 & 1.13 \\
2011 & 55{,}399 & 45{,}432 & 57.5 & 47.1 & 18.0 & 1.07 \\
2012 & 48{,}571 & 40{,}506 & 60.7 & 50.6 & 16.6 & 1.02 \\
2013 & 49{,}947 & 41{,}566 & 60.8 & 50.6 & 16.8 & 1.02 \\
2014 & 61{,}036 & 51{,}342 & 57.2 & 48.1 & 15.9 & 0.97 \\
2015 & 74{,}657 & 65{,}374 & 54.7 & 47.9 & 12.4 & 0.78 \\
2016 & 90{,}218 & 79{,}520 & 51.9 & 45.7 & 11.9 & 0.72 \\
2017 & 116{,}557 & 102{,}655 & 48.4 & 42.6 & 11.9 & 0.53 \\
2018 & 126{,}159 & 112{,}218 & 49.1 & 43.6 & 11.1 & 0.51 \\
2019 & 160{,}142 & 144{,}490 & 49.9 & 45.0 & 9.8 & 0.52 \\
2020 & 94{,}819 & 81{,}364 & 48.0 & 41.2 & 14.2 & 0.53 \\
2021 & 129{,}612 & 104{,}257 & 40.5 & 32.6 & 19.6 & 0.39 \\
2022 & 179{,}598 & 135{,}735 & 37.0 & 28.0 & 24.4 & 0.35 \\
2023 & 228{,}855 & 181{,}425 & 40.1 & 31.8 & 20.7 & 0.33 \\
2024 & 274{,}503 & 214{,}680 & 39.7 & 31.0 & 21.8 & 0.40 \\
2025 & 320{,}054 & 245{,}154 & 37.7 & 28.9 & 23.4 & 0.30 \\
\bottomrule
\end{tabular}